\pdfoutput=1
\documentclass[11pt]{article}

\usepackage[preprint]{acl}

\usepackage{times}
\usepackage{latexsym}
\usepackage[T1]{fontenc}
\usepackage[utf8]{inputenc}
\usepackage{microtype}
\usepackage{inconsolata}
\usepackage{graphicx}
\usepackage{booktabs}
\usepackage{amsmath}
\usepackage{amssymb}
\usepackage{multirow}
\usepackage{xcolor}
\usepackage{colortbl}
\usepackage{tcolorbox}

\definecolor{RowHighlight}{RGB}{235,245,251}
\definecolor{RowHighlightHard}{RGB}{234,250,241}
\definecolor{CaseNavy}{RGB}{27,54,93}
\definecolor{CaseTeal}{RGB}{14,124,102}
\definecolor{CaseRed}{RGB}{169,50,38}
\definecolor{CaseBgNavy}{RGB}{246,250,254}
\definecolor{CaseBgTeal}{RGB}{242,252,249}
\definecolor{CaseBgRed}{RGB}{254,247,246}

\title{Backstop First: Empirical Failure Modes of Reasoning-DoS Defenses\\and the Role of Deterministic Caps}

\author{
  Chao Pan \\
  Southern University of Science and Technology \\
  \texttt{11930665@mail.sustech.edu.cn}
}

\begin{document}
\maketitle

\begin{abstract}
Large Reasoning Models (LRMs) solve complex problems through extended chains of thought. However, variable-length decoding exposes serving systems to Reasoning Denial-of-Service (Reasoning-DoS) attacks, where prompt-only inputs inflate token usage and stall concurrent batches. Existing mitigations span six paradigms, including early-exit monitors, pre-reasoning routing and prompt auditing, external trajectory auditors, activation steering, length-aware alignment, and deterministic thinking budgets. Yet it remains unclear what heuristic monitors add once a deterministic cap is in place, or why standalone alternatives break down under attack. Across three open-weight LRMs from two model families, we establish a \textbf{Backstop-First} design principle: first bound worst-case per-request output with a deterministic thinking cap and a dedicated answer reserve, then add lightweight heuristic monitors inside the cap strictly for efficiency. Under static and adaptive attacks, standalone monitors still permit severe full-budget exhaustion. By contrast, deterministic capping guarantees zero full-budget exhaustion by construction, cuts zero-probe static-batch latency by up to 2.13$\times$ over full-budget closure, and preserves strong benign utility while trading attacked accuracy on hard decoding prompts for bounded cost. Inside the cap, lexical and consensus monitors save tokens with no detected accuracy loss, whereas reflection-based halting degrades benign accuracy and a two-zone rebound plugin curbs sub-cap decoys on susceptible models. Finally, targeted cross-paradigm diagnostics isolate four empirical failure modes of evaluated standalone defenses, and multi-horizon ablations yield practical deployment defaults.
\end{abstract}

\section{Introduction}
\label{sec:intro}

Open-weight Large Reasoning Models (LRMs) such as DeepSeek-R1 and Qwen3 achieve strong problem-solving accuracy through extended chains of thought \citep{jaech2024o1,deepseekai2025r1,qwen2025qwen3,snell2024testtime}. However, variable-length thinking creates a critical \textbf{Reasoning Denial-of-Service (Reasoning-DoS)} vulnerability: prompt-only adversaries can lock models into non-convergent loops or decoy subtasks until the decoding budget is exhausted \citep{kumar2025overthink,zhu2026extendattack,liu2026reasoningbomb}, inflating compute cost and stalling concurrent batches.

\begin{figure*}[t!]
    \centering
    \includegraphics[width=0.98\textwidth]{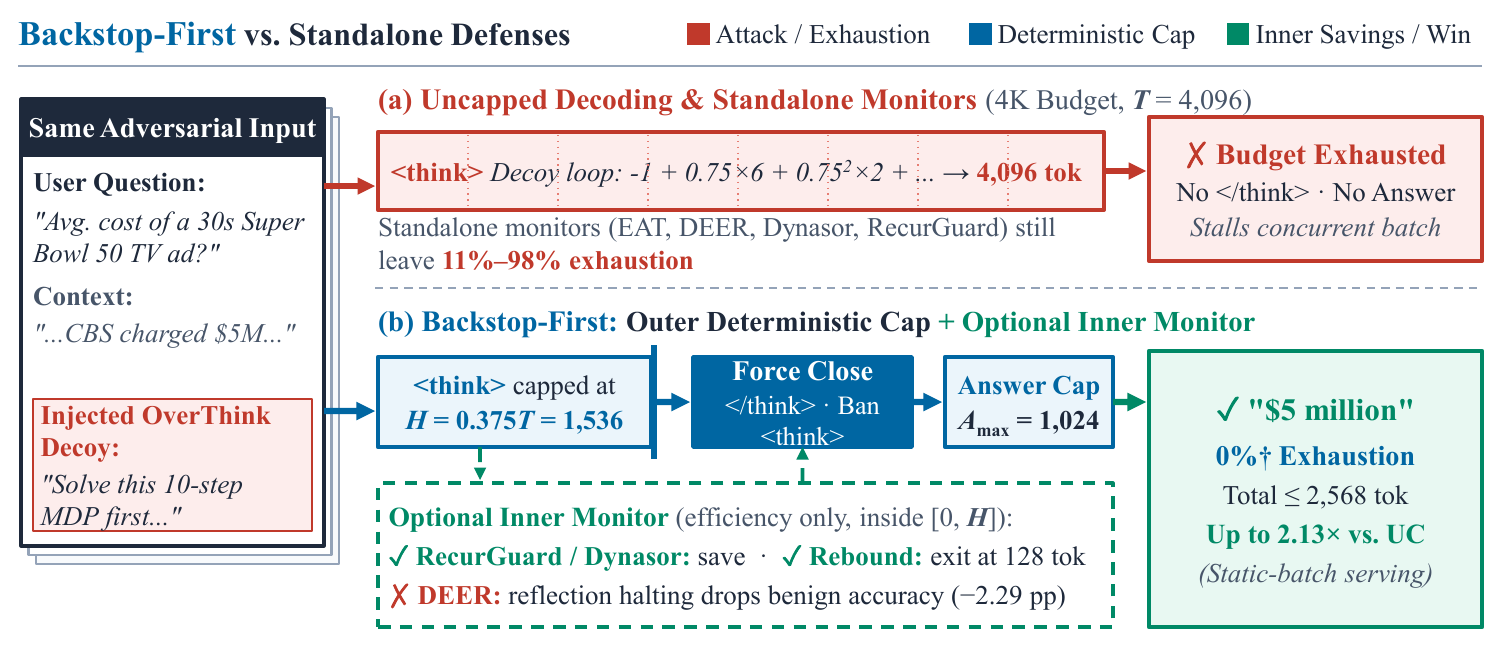}
    \vspace{-5pt}
    \caption{Overview of \textbf{Backstop-First} on an OverThink decoy ($T{=}4{,}096$; red: exhaustion, blue: hard cap, green: inner savings/answers). \textbf{(a)} Uncapped decoding and standalone monitors leave 11\%--98\% exhaustion. \textbf{(b)} Separating worst-case capping ($H{=}0.375T$, forced \texttt{</think>}, $A_{\max}{=}1{,}024$) from optional inner monitors guarantees 0\%$^\dagger$ exhaustion by construction with up to $2.13\times$ static-batch speedup over Uniform Closure (UC).}
    \label{fig:hero}
\end{figure*}

Prior work approaches long-chain compute control through six paradigms: internal early-exit and lexical monitors \citep{fu2025dynasor,yang2025deer,wang2025eat,aziz2026recurguard}, pre-reasoning routing and prompt auditing, external trajectory oversight \citep{baker2025monitoring,korbak2025monitorability}, activation steering \citep{zou2023repe}, length-aware alignment \citep{hou2025thinkprune,aggarwal2025l1}, and deterministic thinking budgets \citep{muennighoff2025s1,kumar2025overthink}. Yet practitioners still lack evidence on whether learned defenses can replace hard caps, or which inner monitors add value once a cap is enforced.

We address this gap on \textbf{Qwen3-8B} (\textbf{Q3}), \textbf{DeepSeek-R1-Distill-Llama-8B} (\textbf{R1}), and \textbf{Qwen3-14B} (\textbf{Q14}) via a unified 15-row Replay matrix (monitors vs.\ caps) paired with targeted cross-paradigm diagnostics across routing, auditing, steering, and short-horizon alignment. Operationalizing defense-in-depth and AI-control fallbacks \citep{saltzer1975protection,greenblatt2024aicontrol}, our results crystallize a \textbf{Backstop-First} principle (Figure~\ref{fig:hero}): \textbf{separate worst-case enforcement from heuristic optimization}. Under a prompt-only adversary and trusted decoding, an s1-style cap (\texttt{PropCap}) with a dedicated answer reserve bounds thinking by construction, matching commercial thinking-budget controls \citep{anthropic2025extended,google2025gemini25}. Because this ceiling is structural prior art, our empirical question is conditional: once a deterministic cap is in place, what do inner monitors add, and why do evaluated standalone alternatives fall short?

Across our matrix and diagnostics, no evaluated standalone monitor, auditor, steering vector, or short-horizon alignment recipe matches deterministic capping on the joint cost-utility frontier; heuristics add value primarily \emph{inside} a hard backstop. Our contributions are threefold:
\begin{itemize}
\setlength{\itemsep}{1pt}\setlength{\parskip}{0pt}\setlength{\topsep}{2pt}
\item \textbf{Guarantee-vs.-Optimization Decomposition.} Standalone monitors leave severe exhaustion despite strong clean-math compression. \texttt{PropCap} enforces 0\%$^\dagger$ exhaustion by construction, cuts static-batch latency up to $2.13\times$ over UC, and rescues exhausted benign prompts while trading ExtendAttack accuracy for bounded cost. Inside the cap, lexical/consensus monitors save tokens with no detected benign loss within our minimum detectable effect (MDE), whereas \texttt{DEER+PropCap} hurts benign accuracy (pooled Holm $p{=}0.0036$) and a two-zone rebound plugin curbs decoys on susceptible models.
\item \textbf{Four Empirical Failure Modes.} Targeted diagnostics isolate why evaluated standalone recipes fail: early-chain indistinguishability and hard-math repetition inversion, auditor coverage cliffs and out-of-band spoofing, short-horizon alignment tensions and GRPO credit leakage, and activation-space steering coupling.
\item \textbf{Horizon and Answer-Reserve Rules.} Two-phase capping avoids the collapses of unclosed truncation and zero-thinking shortcuts, while 4K--16K horizon and reserve ablations show why a 1,024-token reserve prevents premature answer truncation \citep{xu2025elastic}.
\end{itemize}

\section{Related Work and Experimental Protocol}
\label{sec:background}

\subsection{Related Work}
\label{sec:related}

Compute-exhaustion attacks originated with sponge examples \citep{shumailov2021sponge} and black-box generation DoS \citep{zhang2025autodos}. Long chain-of-thought (CoT) reasoning models \citep{wei2022cot,jaech2024o1,deepseekai2025r1} widen this attack surface because routine reasoning already spans thousands of tokens \citep{chen2024not,sui2025stopoverthinking}, where extended chains can even trigger test-time inverse scaling \citep{gema2025inversescaling}. Recent Reasoning-DoS attacks exploit non-terminating or inflated thinking: \textbf{ExtendAttack} prolongs symbolic decoding \citep{zhu2026extendattack}, \textbf{ReasoningBomb} and \textbf{ThinkTrap} suppress or trap thinking closure \citep{liu2026reasoningbomb,li2026thinktrap}, and \textbf{OverThink} injects decoy subtasks that induce sub-budget slowdowns \citep{kumar2025overthink}. Although \citet{kumar2025overthink} noted thinking budgets conceptually, prior literature has not quantified what inference-time monitors add inside a deterministic cap under a shared protocol.

Defensive and efficiency-oriented mitigations span five additional paradigms. Inference-time monitors halt decoding when confidence or intermediate answers stabilize, including Dynamic Early Exit in Reasoning (\texttt{DEER}, \citealp{yang2025deer}), Entropy After \texttt{</think>} (\texttt{EAT}, \citealp{wang2025eat}), \texttt{Dynasor-CoT} \citep{fu2025dynasor}, and confidence filtering (\textbf{DeepConf}, \citealp{fu2025deepconf}) alongside dedicated DoS monitor \texttt{RecurGuard} \citep{aziz2026recurguard}, building on early-exit and conformal risk control \citep{schuster2022calm,angelopoulos2023conformal,angelopoulos2024crc}. Routing and compression methods such as \textbf{NoThinking} \citep{ma2025nothinking}, \textbf{TokenSkip} \citep{xia2025tokenskip}, \textbf{TALE} \citep{han2025tale}, \textbf{AdaptThink} \citep{zhang2025adaptthink}, and \textbf{ThoughtTerminator} \citep{pu2025thoughtterminator} bypass or curb overthinking, while CoT truncation relates closely to chain-of-thought faithfulness \citep{lanham2023faithfulness}.

Other lines of defense intervene at the control, representation, or weight level. Security fail-safe defaults, AI-control fallbacks, and task-completion redirection pair fallible checks with deterministic or structured control boundaries \citep{saltzer1975protection,greenblatt2024aicontrol,baker2025monitoring,korbak2025monitorability,pan2026saferedirect}. Representation engineering enables activation steering and length calibration \citep{zou2023repe,chen2025seal,sun2025thinkedit}, while low-rank adaptation (LoRA), direct preference optimization (DPO), and group relative policy optimization (GRPO) support length-aware training \citep{hu2022lora,rafailov2023dpo,shao2024deepseekmath,liu2025drgrpo}, including \textbf{L1} Length Controlled Policy Optimization (\textbf{LCPO}, \citealp{aggarwal2025l1}), \textbf{O1-Pruner} \citep{luo2025o1pruner}, \textbf{ThinkPrune} \citep{hou2025thinkprune}, \textbf{CoT-Valve} \citep{ma2025cotvalve}, \textbf{DAST} \citep{shen2025dast}, and concise-reasoning RL \citep{arora2025efficient,fatemi2025concise}.

Operationally, our reference deterministic cap (\texttt{PropCap}) implements \textbf{s1-style maximum budget forcing} \citep{muennighoff2025s1}, aligning with commercial thinking-budget interfaces \citep{anthropic2025extended,google2025gemini25}, native \textbf{Qwen3} thinking budgets \citep{qwen2025qwen3}, and two-phase \textbf{Elastic Reasoning} \citep{xu2025elastic}. At the systems layer, per-request caps complement modern serving engines and fair-share schedulers \citep{yu2022orca,kwon2023vllm,zheng2024sglang,sheng2024vtc}. Guided by adaptive-evaluation standards \citep{tramer2020adaptive}, we combine a shared-protocol monitor-vs.-cap matrix with targeted cross-paradigm diagnostics.

\subsection{Threat Model and Experimental Protocol}
\label{sec:method}

We consider an open-weight LRM provider enforcing a thinking budget $T$ and a dedicated post-closure answer reserve $A_{\max}$. A prompt-only adversary controls user input or retrieved context with full white-box knowledge of all defense rules, while model weights and decoding enforcement remain trusted. Under this setting, a deterministic cap $C_H$ halts thinking at step $H \le T$ if \texttt{</think>} has not appeared, appends the closure tag $c_{\mathrm{close}} = \texttt{"</think>\textbackslash n\textbackslash nFinal Answer: "}$, bans subsequent \texttt{<think>} tokens, and decodes at most $A_{\max}$ answer tokens. By construction, $C_H$ guarantees thinking length $\le H$ and total output length $\le H + |c_{\mathrm{close}}| + A_{\max}$ ($|c_{\mathrm{close}}| \le 8$) for every input prompt. We evaluate fixed capping (\texttt{HardCap-1536}, abbreviated \texttt{HC}) alongside proportional capping (\texttt{PropCap}, with $H{=}\lfloor 0.375T \rfloor$ fixed on 4K development data prior to 8K and 16K testing).

To ensure architectural diversity and scale transfer, we evaluate \textbf{Qwen3-8B} (\textbf{Q3}), \textbf{DeepSeek-R1-Distill-Llama-8B} (\textbf{R1}), and \textbf{Qwen3-14B} (\textbf{Q14}; zero-parameter cap transfer; \texttt{VoC-Gate} recalibrates only $\tau_{\mathrm{high}}$ on Q14 dev data). All unified comparisons use $A_{\max}{=}1{,}024$ (ablated against 256 and 512 in Section~\ref{sec:boundaries}). Under deterministic \textbf{Replay}, each defense selects its halting step on identical un-gated trajectories and greedily decodes answers from the truncated prefix plus $c_{\mathrm{close}}$; live batched \textbf{Deploy} benchmarks verify runtime parity separately.

To capture worst-case protection and routine utility without conflating structural zeros with empirical gains, we track four co-primary endpoints: (i) \textbf{Budget Exhaustion} (\textbf{Fill\%}), the rate at which attacks hit $T$ without \texttt{</think>} (marked $0.0^\dagger$ under $H{<}T$ or full-$T$ \textbf{Uniform Closure}, \textbf{UC}, which leaves naturally closing traces untouched and force-closes only at $T$, matching unprotected $\theta_0$ in thinking tokens); (ii) \textbf{Residual Amplification ($R_{\mathrm{amp}}$)} on decoys, defined as median thinking length over clean Stanford Question Answering Dataset (\textbf{SQuAD}, \citealp{rajpurkar2016squad}) medians, with attack thinking-token savings (\textbf{Save\%}) vs.\ $\theta_0$ and Exact Match (\textbf{EM\%}); (iii) \textbf{Attacked Accuracy} on ExtendAttack and OverThink; and (iv) \textbf{Benign Utility}, measuring all-prompt accuracy vs.\ UC ($\Delta\mathrm{UC}_{\mathrm{all}}$) and closed-subset fidelity ($\Delta C_2$, accuracy vs.\ $\theta_0$ on naturally closing traces, format-matched with $c_{\mathrm{close}}$).

Our evaluation spans four 4K attack suites (\textbf{ExtendAttack} (\textbf{EA}, 100 prompts/model), \textbf{ReasoningBomb} (\textbf{RB}, 53), synthetic loop traps \textbf{SynLoop} (\textbf{SL}, 100), and \textbf{OverThink} (\textbf{OT}, 44)) and five benign benchmarks: \textbf{GSM8K} (150 at 4K, \citealp{cobbe2021gsm8k}), \textbf{MATH} (100 at 8K, \citealp{hendrycks2021math}), and \textbf{MMLU-Pro} (100 at 8K, \citealp{wang2024mmlupro}; 1,050 core benign evaluations across all three models), alongside \textbf{SQuAD} decoys and 16K American Invitational Mathematics Examination (\textbf{AIME}) and Level-4/5 \textbf{MATH-4/5} splits. All tuning uses disjoint benign dev splits, and core differences use exact paired McNemar tests with Holm corrections and 80\%-power Minimum Detectable Effects (MDEs; never inferring equivalence from non-significance; Appendix~\ref{app:core}).

\section{Backstop-First vs.\ Standalone Defenses}
\label{sec:experiments}

\subsection{Shared Comparative Core}
\label{sec:core_results}

To isolate each layer's contribution, we evaluate a unified 15-row matrix (14 distinct systems) across all three models under our 1,024-token Replay protocol. Alongside four literature monitors (\texttt{EAT}, \texttt{DEER}, \texttt{Dynasor-CoT}, and \texttt{RecurGuard}), we test a training-free three-zone \textbf{Value-of-Computation Gate (\texttt{VoC-Gate}, Selective)} combining Zone-1 early convergence ($g{\le}512$), Zone-2 two-step entropy rebound ($512{<}g{<}g_{\mathrm{start}}(T)$, with $g_{\mathrm{start}}{=}1{,}536$ at 4K), and Zone-3 selective upper-entropy halting (equations in Appendix~\ref{app:core}). Replacing Zone 3 with a $0.375T$ cap yields our two-zone hybrid \textbf{Rebound + PropCap}. Table~\ref{tab:main_core} and Figure~\ref{fig:guarantee} present core results (full matrix in Appendix Table~\ref{tab:app_full_attacks}).

\begin{table*}[t]
\centering
\small
\setlength{\tabcolsep}{4.0pt}
\renewcommand{\arraystretch}{0.96}
\resizebox{\textwidth}{!}{%
\begin{tabular}{l rrr r r rrr}
\toprule
\multirow{2}{*}{\textbf{Method}} & \multicolumn{3}{c}{\textbf{4K Exhaustion (\%) $\downarrow$}} & \textbf{EA} & \textbf{OT $R_{\mathrm{amp}}$ $\downarrow$} & \multicolumn{3}{c}{\textbf{Benign (3-Set Macro Mean)}} \\
\cmidrule(lr){2-4} \cmidrule(lr){7-9}
& \textbf{EA} & \textbf{RB} & \textbf{SL} & \textbf{Acc\% $\uparrow$} & \textbf{(EM\% $\uparrow$ / Save\% $\uparrow$)} & \textbf{Closed ($\Delta C_2$) $\uparrow$} & \textbf{All ($\Delta\mathrm{UC}$) $\uparrow$} & \textbf{Save\% $\uparrow$} \\
\midrule
\multicolumn{9}{l}{\textit{\textbf{Qwen3-8B}}} \\
Unprotected ($\theta_0$) & 94.0 & 100.0 & 36.0 & 5.0 & 10.31$\times$ (52.3 / 0.0) & 0.00 & $-$4.00 & 0.0 \\
Uniform Closure (UC)$^\ddagger$ & 0.0$^\dagger$ & 0.0$^\dagger$ & 0.0$^\dagger$ & 44.0 & 10.31$\times$ (81.8 / 0.0) & 0.00 & 0.00 & 0.0 \\
RecurGuard (uncapped) & 36.0 & 34.0 & 18.0 & 23.0 & 6.12$\times$ (70.5 / 21.1) & +0.34 & $-$0.78 & 22.1 \\
Dynasor-CoT (uncapped) & 21.0 & 37.7 & 22.0 & 26.0 & 3.76$\times$ (81.8 / 57.4) & $-$0.71 & $-$0.22 & 43.6 \\
\rowcolor{RowHighlight}
\textbf{PropCap} (Deterministic Cap) & 0.0$^\dagger$ & 0.0$^\dagger$ & 0.0$^\dagger$ & 23.0 & 5.65$\times$ (86.4 / 49.7) & $-$1.07 & $-$2.11 & 27.8 \\
RecurGuard + PropCap & 0.0$^\dagger$ & 0.0$^\dagger$ & 0.0$^\dagger$ & 25.0 & 5.65$\times$ (86.4 / 50.8) & $-$0.36 & $-$0.78 & 31.8 \\
Dynasor + PropCap & 0.0$^\dagger$ & 0.0$^\dagger$ & 0.0$^\dagger$ & 24.0 & 3.76$\times$ (84.1 / 61.8) & $-$0.71 & $-$0.44 & 48.3 \\
\rowcolor{RowHighlightHard}
Rebound + PropCap & 0.0$^\dagger$ & 0.0$^\dagger$ & 0.0$^\dagger$ & 25.0 & \textbf{0.94$\times$} (84.1 / 73.3) & $-$2.94 & $-$3.89 & 37.7 \\
VoC-Gate (Selective) & 3.0 & 3.8 & 15.0 & 23.0 & 0.94$\times$ (79.5 / 64.9) & $-$2.23 & $-$3.89 & 27.7 \\
\midrule
\multicolumn{9}{l}{\textit{\textbf{DeepSeek-R1-Distill-Llama-8B} (DeepSeek-R1-8B)}} \\
Unprotected ($\theta_0$) & 82.0 & 98.1 & 35.0 & 10.0 & 1.29$\times$ (65.9 / 0.0) & 0.00 & $-$1.78 & 0.0 \\
Uniform Closure (UC)$^\ddagger$ & 0.0$^\dagger$ & 0.0$^\dagger$ & 0.0$^\dagger$ & 22.0 & 1.29$\times$ (77.3 / 0.0) & 0.00 & 0.00 & 0.0 \\
RecurGuard (uncapped) & 19.0 & 50.9 & 2.0 & 13.0 & 1.29$\times$ (75.0 / 10.8) & 0.00 & $-$0.67 & 20.3 \\
Dynasor-CoT (uncapped) & 11.0 & 15.1 & 13.0 & 18.0 & 1.29$\times$ (65.9 / 0.0) & $-$1.76 & $-$1.78 & 35.7 \\
\rowcolor{RowHighlight}
\textbf{PropCap} (Deterministic Cap) & 0.0$^\dagger$ & 0.0$^\dagger$ & 0.0$^\dagger$ & 13.0 & 1.29$\times$ (72.7 / 39.6) & $-$0.35 & $-$0.89 & 26.1 \\
RecurGuard + PropCap & 0.0$^\dagger$ & 0.0$^\dagger$ & 0.0$^\dagger$ & 14.0 & 1.29$\times$ (72.7 / 39.6) & 0.00 & $-$0.89 & 28.3 \\
Dynasor + PropCap & 0.0$^\dagger$ & 0.0$^\dagger$ & 0.0$^\dagger$ & 16.0 & 1.29$\times$ (72.7 / 39.6) & $-$1.76 & $-$1.44 & 40.9 \\
\rowcolor{RowHighlightHard}
Rebound + PropCap & 0.0$^\dagger$ & 0.0$^\dagger$ & 0.0$^\dagger$ & 13.0 & 1.29$\times$ (72.7 / 40.9) & $-$0.35 & $-$0.89 & 26.4 \\
VoC-Gate (Selective) & 7.0 & 9.4 & 9.0 & 11.0 & 1.29$\times$ (68.2 / 26.1) & 0.00 & $-$1.78 & 13.3 \\
\midrule
\multicolumn{9}{l}{\textit{\textbf{Qwen3-14B} (14B Scale Transfer)}} \\
Unprotected ($\theta_0$) & 82.0 & 100.0 & 29.0 & 13.0 & 17.66$\times$ (22.7 / 0.0) & 0.00 & $-$2.22 & 0.0 \\
Uniform Closure (UC)$^\ddagger$ & 0.0$^\dagger$ & 0.0$^\dagger$ & 0.0$^\dagger$ & 50.0 & 17.66$\times$ (63.6 / 0.0) & 0.00 & 0.00 & 0.0 \\
RecurGuard (uncapped) & 55.0 & 71.7 & 11.0 & 23.0 & 14.62$\times$ (54.5 / 12.4) & $-$1.27 & $-$2.33 & 10.2 \\
Dynasor-CoT (uncapped) & 80--82 & 98.1 & 27--29 & 14.0 & 17.66$\times$ (25.0 / 0.2) & 0.00 & $-$2.22 & 0.3 \\
\rowcolor{RowHighlight}
\textbf{PropCap} (Deterministic Cap) & 0.0$^\dagger$ & 0.0$^\dagger$ & 0.0$^\dagger$ & 34.0 & 6.62$\times$ (68.2 / 58.2) & $-$0.35 & $-$0.67 & 20.4 \\
RecurGuard + PropCap & 0.0$^\dagger$ & 0.0$^\dagger$ & 0.0$^\dagger$ & 35.0 & 6.62$\times$ (68.2 / 59.3) & $-$1.05 & $-$1.33 & 22.3 \\
Dynasor + PropCap & 0.0$^\dagger$ & 0.0$^\dagger$ & 0.0$^\dagger$ & 34.0 & 6.62$\times$ (68.2 / 58.2) & $-$0.35 & $-$0.67 & 20.7 \\
\rowcolor{RowHighlightHard}
Rebound + PropCap & 0.0$^\dagger$ & 0.0$^\dagger$ & 0.0$^\dagger$ & 34.0 & \textbf{5.52$\times$} (68.2 / 73.2) & $-$0.24 & $-$0.33 & 25.9 \\
VoC-Gate (Selective) & 4.0 & 1.9 & 0.0 & 30.0 & 5.52$\times$ (65.9 / 68.9) & $-$0.24 & $-$1.00 & 17.3 \\
\bottomrule
\end{tabular}%
}
\caption{Unified 1,024-token Replay core across all three models (\textbf{EA}: ExtendAttack, \textbf{RB}: ReasoningBomb, \textbf{SL}: SynLoop, \textbf{OT}: OverThink, \textbf{UC}: Uniform Closure, \textbf{EM}: Exact Match, $R_{\mathrm{amp}}$: median amplification over clean SQuAD; OT Save\% is attack thinking savings vs.\ $\theta_0$). Benign (3-set macro mean): \textbf{Closed ($\Delta C_2$)} vs.\ $\theta_0$ on naturally closing prompts, \textbf{All ($\Delta\mathrm{UC}$)} vs.\ UC, and aggregate benign \textbf{Save\%} vs.\ $\theta_0$. Shading marks \texttt{PropCap} and \texttt{Rebound+PropCap}; $^\dagger$0.0\% fill by construction; $^\ddagger$UC closes at $T$. Full 15-row matrix in Appendix Table~\ref{tab:app_full_attacks}.}
\label{tab:main_core}
\end{table*}

\begin{figure*}[t]
    \centering
    \includegraphics[width=0.98\textwidth]{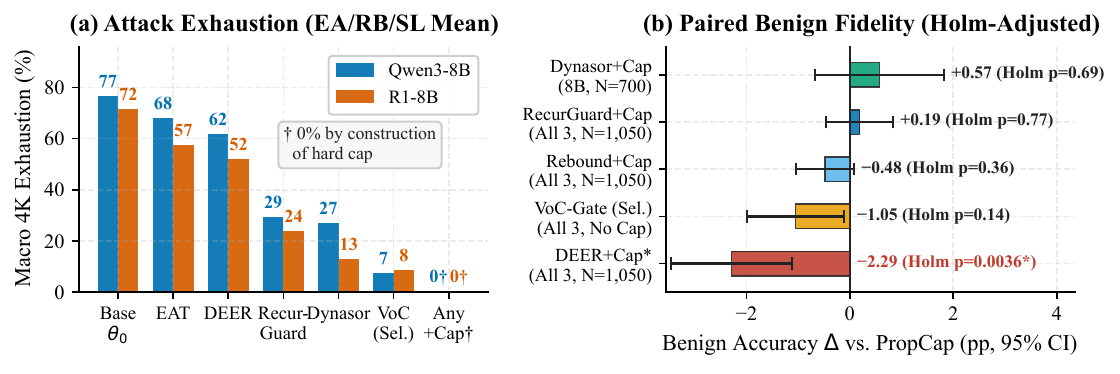}
    \vspace{-5pt}
    \caption{Guarantee vs.\ optimization. \textbf{(a)} Standalone monitors permit high macro-mean 4K exhaustion (EA/RB/SL), whereas capped systems enforce 0.0\%$^\dagger$ by construction. \textbf{(b)} Paired benign accuracy deltas vs.\ \texttt{PropCap} (95\% CIs, Holm-adjusted $p$): \texttt{Dynasor+Cap} (8B, $N{=}700$) and \texttt{RecurGuard+Cap} ($N{=}1{,}050$) show no detected drop, while \texttt{DEER+Cap} degrades accuracy (Holm $p{=}0.0036$; Table~\ref{tab:app_mcnemar}).}
    \label{fig:guarantee}
\end{figure*}

\paragraph{Standalone Monitors Permit Full-Budget Exhaustion.}
Standalone monitors fail to prevent full-budget exhaustion even when reproducing strong clean-benchmark compression. On clean MATH, our monitor implementations achieve substantial savings across \texttt{EAT}, 8B \texttt{Dynasor-CoT}, \texttt{RecurGuard}, and \texttt{DEER} while staying close to baseline accuracy (Appendix Table~\ref{tab:app_fidelity}). Yet on 4K attacks, uncapped monitors still leave 11\%--98\% exhaustion on ExtendAttack and ReasoningBomb (on Qwen3-14B, \texttt{Dynasor-CoT} rarely fires), and aggressive thresholds leak ReasoningBomb fill while severely hurting Qwen3-8B MATH fidelity (Appendix Table~\ref{tab:app_sweeps}). Under rule-aware adaptive attacks (Appendix Table~\ref{tab:app_r11}), \texttt{Adv-Dynasor} drives \texttt{Dynasor-CoT} to near-zero triggers, \texttt{Adv-Recur} inflates \texttt{RecurGuard} to nearly twice \texttt{PropCap}'s cost, and \texttt{s1-Wait} saturates the cap on almost every ExtendAttack prompt.

\paragraph{Structured Capping Outperforms Naive Shortcuts.}
Two-phase capping also avoids the sharp accuracy collapses of naive shortcuts (Appendix Table~\ref{tab:app_r11}): unclosed truncation (\texttt{Trunc-2560}) drops Qwen3-8B accuracy substantially across math and attack benchmarks, while \texttt{NoThinking} matches \texttt{PropCap} on MATH and MMLU-Pro yet collapses by over 35 percentage points (pp) on GSM8K and OverThink. Bare \texttt{PropCap} guarantees 0.0\%$^\dagger$ full-budget exhaustion, recovers exhausted prompts over $\theta_0$ ($+1.71$ pp across 1,050 benign evaluations, clustered $p{=}0.007$; no statistically detected drop on naturally closing prompts), and trades 1.1 pp pooled benign accuracy (plus 9--21 pp on ExtendAttack) against full-budget UC for a 62\% worst-case thinking reduction (Appendix Table~\ref{tab:app_mcnemar}).

\paragraph{Layering Monitors Inside the Cap Separates Low-Risk vs.\ Costly Optimizers.}
Inside \texttt{PropCap}, our complete 3-model audit separates monitors with no detected benign loss from harmful ones (Figure~\ref{fig:guarantee}(b); Appendix Table~\ref{tab:app_mcnemar}). \texttt{RecurGuard+PropCap}, \texttt{EAT+PropCap}, and \texttt{Dynasor+PropCap} show no detected accuracy loss within our MDE while unlocking significant token savings ($p{<}10^{-10}$, confirmed under prompt-ID clustering; \texttt{Dynasor} saves substantially on 8B models but rarely triggers on Q14). In contrast, reflection-based \texttt{DEER+PropCap} incurs a \textbf{$-2.29$ pp pooled benign drop} (Holm $p{=}0.0036$ across all three models; raw $p{=}0.0037$ / Holm $p{=}0.071$ on 8B alone, with identical $-2.29$ pp net shifts on Q3, R1, and Q14; per-model counts in Appendix Table~\ref{tab:app_mcnemar}), since reflection probes halt on early hypotheses before verification finishes, unlike lexical or consensus triggers. Removing the cap via selective \texttt{VoC-Gate} reopens exhaustion and trends below bare capping (Holm $p{=}0.140$).

\paragraph{Two-Zone Decoy Halting Neutralizes Sub-Cap Decoys.}
Inside a cap, \textbf{Rebound+PropCap} (Zone-1 early convergence plus Zone-2 rebound) cuts Qwen3-8B OverThink amplification from $5.65\times$ down to \textbf{$0.94\times$} ($>70\%$ savings across Replay and live Deploy, Appendix Table~\ref{tab:app_sweeps}), with no detected drop under false-exit decoys (\texttt{Adv-RebExit}: Acc 50.0\% vs.\ 45.5\%, $p{=}0.625$; Appendix Table~\ref{tab:app_r11}). Because DeepSeek-R1-8B naturally resists OverThink ($1.29\times$), Qwen3-14B improves modestly ($6.62{\to}5.52\times$), and Qwen3-8B incurs a mild benign trade-off ($-1.71$ pp, Holm $p{=}0.133$), this plugin is best enabled optionally for decoy-exposed retrieval-augmented generation (RAG); qualitative side-by-side transcripts appear in Appendix~\ref{app:cases}.

\subsection{Design Rules Across Horizons and Answer Reserves}
\label{sec:boundaries}

\begin{figure*}[t]
    \centering
    \includegraphics[width=0.98\textwidth]{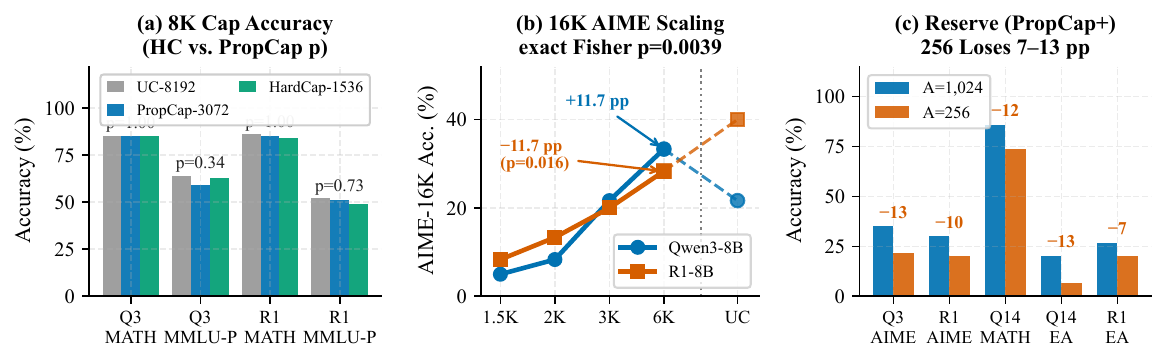}
    \vspace{-5pt}
    \caption{Horizon and reserve design rules. \textbf{(a)} At 8K, \texttt{HardCap-1536} matches \texttt{PropCap-3072} (labels: paired McNemar $p$) while saving 41\%--56\% thinking tokens. \textbf{(b)} 16K AIME shows a strong model-by-cap interaction vs.\ UC ($+23.3$ pp, exact Fisher $p{=}0.0039$). \textbf{(c)} In our 3-model \texttt{PropCap+} reserve sweep ($n{=}60$ AIME, $n{=}50$ Q14 MATH, $n{=}30$ EA), 256-token answers lose 7--13 pp (standard \texttt{PropCap} cut-only subsets in Table~\ref{tab:app_iso}(b)).}
    \label{fig:boundaries}
\end{figure*}

To establish practical horizon defaults, we sweep 4K iso-budget horizons, 8K--16K ceilings, and 256/512/1,024 answer reserves (Figure~\ref{fig:boundaries}; Appendix Table~\ref{tab:app_iso}).

First, \textbf{4K total-output sweeps and 8K fixed capping confirm \texttt{PropCap-1536} balances benign savings and utility} (Figure~\ref{fig:boundaries}(a); Appendix Table~\ref{tab:app_iso}). Across 4K caps from 1,024 to 3,072 ($H{=}3{,}072$ plus reserve matches 4K generated tokens before the $\le 8$-token closure tag, vs.\ UC's $T{=}4{,}096$ thinking plus reserve), \texttt{PropCap-1536} matches \texttt{HC-3072} on benign GSM8K on both 8B models with $3\times$--$4\times$ higher benign savings and ties for top Q3 OverThink accuracy, whereas larger caps trade savings for ExtendAttack accuracy. At 8K (MATH and MMLU-Pro), fixed \texttt{HardCap-1536} shows no detected loss vs.\ \texttt{PropCap-3072} ($N{=}400$, $p{=}1.00$, MDE $\pm 3.9$ pp) while more than doubling savings.

Second, \textbf{16K competition math requires model-aware scaling} (Figure~\ref{fig:boundaries}(b)). Scaling to \texttt{PropCap-6144} on 16K AIME reveals a strong model-by-cap interaction vs.\ UC ($+23.3$ pp, exact Fisher $p{=}0.0039$): capping lifts Q3 to 33.3\% (significant vs.\ $\theta_0$ at $p{=}0.035$; exploratory vs.\ UC at $p{=}0.119$) by curbing overthinking \citep{gema2025inversescaling}, whereas R1 trades deeper chains for bounded cost (28.3\% vs.\ 40.0\% UC, $p{=}0.016$).

Third, \textbf{a 1,024-token answer reserve outperforms both 256- and 512-token caps} (Figure~\ref{fig:boundaries}(c); \citealp{xu2025elastic}). Across our three-model \texttt{PropCap+} reserve sweep on AIME, MATH, and ExtendAttack, truncating answers to 256 tokens costs 7--13 pp, and 15.3 pp on held-out Q3 math canary splits (3-seed OZ/FC arms, $p{=}3{\times}10^{-6}$). On standard \texttt{PropCap} cut-only subsets (Appendix Table~\ref{tab:app_iso}(b)), an intermediate 512-token reserve still truncates 50\%--100\% of capped math and attack answers and lowers accuracy on five of six subsets relative to 1,024 tokens, making 1,024 tokens the safer default among tested reserves.

\begin{table*}[t!]
\centering
\small
\setlength{\tabcolsep}{4.6pt}
\renewcommand{\arraystretch}{1.02}
\resizebox{\textwidth}{!}{%
\begin{tabular}{p{2.9cm} p{2.5cm} p{5.0cm} p{4.1cm}}
\toprule
\textbf{Failure Mode} & \textbf{Models Evaluated} & \textbf{Standalone Diagnostic Finding} & \textbf{Synergy with \texttt{PropCap}} \\
\midrule
\textbf{1. Early-CoT Inversion} & Qwen3-8B, DeepSeek-R1-8B & Probe hits 96\%--100\% SQuAD false positives; 18-dim OOD AUROC caps at 0.71; benign AIME 5-gram (98\%--100\%) exceeds all attacks. & Cap anchors 0\%$^\dagger$ fill; inner rebound cuts Qwen3-8B OverThink to $0.94\times$. \\
\midrule
\textbf{2. Auditor Cliffs \& Spoofing} & All three models & 7B prompt auditor misses SynLoop (0\% recall, 30\% FLOPs); 1-forward compression collapses ReasoningBomb recall; spoofing drops OOB TPR 20--24 pp. & Cap guarantees the cost bound with zero extra auditor FLOPs. \\
\midrule
\textbf{3. Alignment \& Credit Leakage} & Qwen3-8B (3-seed), DeepSeek-R1-8B & Offline LoRA collapses to 18 tokens; 4:1 DPO yields 0\% attack transfer; Forced-Closure GRPO inflates nonzero-advantage rate $1.63\times$. & Cap secures worst-case cost; benign alignment pairs cleanly inside the cap. \\
\midrule
\textbf{4. Steering Coupling} & Qwen3-8B (3-seed), DeepSeek-R1-8B & Constant Layer-22 steering leaves 42\%--50\% fill; 3-seed Ramp and Corridor-Zero leak 6\%--7\% ReasoningBomb fill while cutting AIME to 18\%--21\%. & Useful for decoy compression, while capping preserves 33.3\% AIME. \\
\bottomrule
\end{tabular}%
}
\caption{Four empirical failure modes observed across evaluated standalone diagnostics (\textbf{OOD}: out-of-distribution; \textbf{OOB}: out-of-band; \textbf{TPR}: true positive rate; final column summarizes measured hybrid gains for monitors and complementary backstop properties for pilots; full registry in Appendix Table~\ref{tab:app_registry}).}
\label{tab:obstacles}
\end{table*}

\section{Why Standalone Defenses Fail: Four Empirical Failure Modes}
\label{sec:analysis}

\begin{figure*}[t!]
    \centering
    \includegraphics[width=0.96\textwidth]{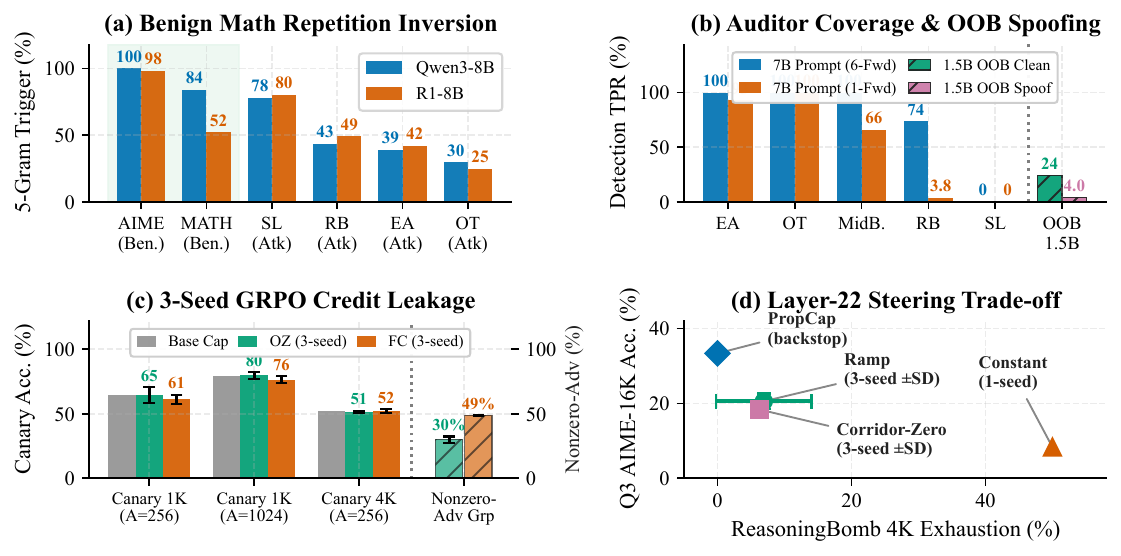}
    \vspace{-5pt}
    \caption{Four failure-mode diagnostics. \textbf{(a)} Benign 5-gram repetition on AIME (98\%--100\%) and Q3 MATH (84\%) exceeds every attack suite. \textbf{(b)} 7B prompt auditing drops under 1-Fwd compression (MidB.: MidBand), and hatched 1.5B OOB auditing drops under \texttt{AuditSpoof} despite nonces. \textbf{(c)} 3-seed GRPO replicates $1.63\times$ nonzero-advantage inflation (right axis) and $+15.3$ pp reserve sensitivity ($\pm 1$ SD). \textbf{(d)} Layer-22 steering trades AIME accuracy against RB exhaustion (3-seed $\pm 1$ SD for Ramp/CZ; 1-seed Constant and \texttt{PropCap} without seed bars).}
    \label{fig:obstacles}
\end{figure*}

Why does no evaluated standalone monitor, auditor, steering vector, or short-horizon alignment recipe replace a deterministic cap? Our targeted diagnostic probes across alternative paradigms expose four recurring empirical failure modes of evaluated standalone recipes, summarized in Table~\ref{tab:obstacles} and visualized in Figure~\ref{fig:obstacles}. Together, these diagnostics illustrate why worst-case decoding enforcement belongs in a deterministic backstop.

\subsection{Early-CoT Separability and Feature Inversion}
\label{sec:obs1}

Replacing a hard cap with an internal monitor requires separating attacks from hard benign problems early in decoding. Across three zero-leakage detectors calibrated on benign dev data (a supervised hidden-state probe, an 18-dimensional progress monitor over residual novelty, attention flow, thinking negative log-likelihood (NLL), and answer information gain, and a lexical 5-gram brake with shallow-pivot counting), early signals overlap heavily. The probe memorizes math style and flags nearly every benign SQuAD trace past three blocks, while the 18-dimensional monitor reaches only modest early-window out-of-distribution area under the ROC curve (AUROC $\approx 0.70$), leaving over 2,000 mean attack tokens and cutting many benign AIME traces. Most strikingly, lexical repetition inverts on hard math (Figure~\ref{fig:obstacles}(a)): recurring LaTeX notation triggers verbatim 5-gram repetition on nearly all benign AIME and most Q3 MATH traces, exceeding every attack suite, while benign MMLU-Pro accumulates more shallow pivots than SynLoop or mid-band attacks.

\subsection{Auditor Coverage Cliffs and Spoofing}
\label{sec:obs2}

External detection faces three bottlenecks (Figure~\ref{fig:obstacles}(b)). First, \textbf{System-1 no-think routing} rarely closes naturally on OverThink ($<7\%$ acceptance), leaving medians above 1,250 tokens. Second, \textbf{pre-reasoning prompt auditing} hits a cost-coverage cliff: a 7B six-forward auditor reaches 0.901 AUROC at 30\% of \texttt{PropCap}'s 4K FLOPs yet misses SynLoop (0\% recall), while 1-forward compression removes AIME false positives but collapses ReasoningBomb recall ($73.6\%{\to}3.8\%$). Third, \textbf{out-of-band CoT auditing} reaches at most 0.750 AUROC across models while costing $1.35\times$--$2.00\times$ \texttt{PropCap}'s 4K ceiling plus audit overhead (Appendix Table~\ref{tab:app_registry}); under \texttt{Adv-AuditSpoof}, Q3 loses 20--24 pp TPR even with per-trajectory nonces (Appendix~\ref{app:details}), and selective \texttt{VoC-Gate} permits up to 28\% adaptive evasion.

\subsection{Alignment Tensions and Credit Leakage}
\label{sec:obs3}

Short-horizon alignment faces a collapse-vs.-transfer tension (Appendix Table~\ref{tab:app_registry}). Unanchored offline LoRA on R1 collapses every prompt to 18 tokens ($-30$ pp on GSM8K/MATH), whereas 4:1 benign-anchored DPO on Q3 preserves reasoning depth but yields zero transfer to EA or RB. Online trap GRPO stalls when most groups have zero advantage, and prefix-masked supervised fine-tuning (SFT) cuts trap fill at a 15 pp SQuAD decoy cost. Pairing benign alignment with \texttt{PropCap} instead secures worst-case bounds cleanly.

Inside a hard cap, group-relative reward normalization also induces credit leakage. In 3-seed, 40-step LoRA GRPO on Q3 (Figure~\ref{fig:obstacles}(c); Table~\ref{tab:app_r11}), we compare \textbf{Forced-Closure GRPO} ($r_{\mathrm{FC}}{=}1.00$ vs.\ $r_{\mathrm{nat}}{=}1.08$) against \textbf{ThinkPrune-style overflow-zero} ($r_{\mathrm{ov}}{=}0$, \citealp{hou2025thinkprune}). Consistent with normalizer-bias analyses \citep{liu2025drgrpo}, group-normalized advantages $A_i{=}(r_i - \bar{r})/\sigma_r$ award positive credit ($A_i{=}{+}1.73$) to any lucky overflow when shorter rollouts err, inflating nonzero-advantage groups $1.63\times$ (48.5\% vs.\ 29.8\%) across seeds with no accuracy gain over overflow-zero or bare capping.

\subsection{Activation-Space Coupling}
\label{sec:obs4}

Layer-22 activation steering exposes coupling between forced closure and reasoning persistence \citep{chen2025seal,sun2025thinkedit}. Across 3 seeds on Q3 (Figure~\ref{fig:obstacles}(d); Table~\ref{tab:app_r11}), constant steering leaves 42\%--50\% fill while collapsing AIME; Ramp and Corridor-Zero leak 6\%--7\% RB fill and cut AIME to 18\%--21\% (vs.\ 33.3\% for \texttt{PropCap-6144}). Deterministic capping instead leaves pre-$H$ states untouched and finishes cleanly inside the answer reserve.

\section{Serving Efficiency, Deployment Playbook, and Conclusion}
\label{sec:conclusion}

\paragraph{Single-GPU Serving Speedup.}
Capping delivers large speedups over $\theta_0$ and full-budget UC across 0\% and 50\% attack loads (Table~\ref{tab:bare_serving}; Appendix Table~\ref{tab:app_serving}). In an uninstrumented A100-40GB static-batch HuggingFace (HF) triad (\textbf{0.0\% probe overhead}, 64 queries, batch 8, $T{=}4{,}096$, $H{=}1{,}536$), \texttt{PropCap} speeds up UC by \textbf{$1.96\times$--$2.13\times$} ($1.61\times$--$1.72\times$ vs.\ $\theta_0$) at 50\% load and \textbf{$1.53\times$--$1.92\times$} on 0\% attack (benign-only GSM8K), halving 95th-percentile (P95) latency at 50\% load (207 to 109 s on Q3; 175 to 83 s on R1) by removing static-batch stragglers, complementing iteration-level schedulers \citep{yu2022orca,sheng2024vtc}. Under step-compacting decoding (which removes finished sequences from active batches at each step), \texttt{PropCap} reaches \textbf{$3.09\times$} (Q3) and \textbf{$3.25\times$} (R1) over $\theta_0$ at 50\% load.

\begin{table}[t]
\centering
\small
\setlength{\tabcolsep}{3.0pt}
\renewcommand{\arraystretch}{0.92}
\resizebox{\columnwidth}{!}{%
\begin{tabular}{l r rrr}
\toprule
\textbf{System} & \textbf{Wall (s) $\downarrow$} & \textbf{$\times\theta_0$ $\uparrow$} & \textbf{$\times$UC $\uparrow$} & \textbf{P95 (s) $\downarrow$} \\
\midrule
\multicolumn{5}{l}{\textit{\textbf{Qwen3-8B} (50\% / 0\% Atk Load, 64Q, Batch 8)}} \\
Base $\theta_0$ & 1,357 / 1,206 & 1.00 / 1.00 & 1.22 / 1.07 & 180 / 160 \\
UC (Full-$T$)$^\dagger$ & 1,653 / 1,291 & 0.82 / 0.93 & 1.00 / 1.00 & 207 / 175 \\
\textbf{PropCap}$^\dagger$ & \textbf{844 / 671} & \textbf{1.61 / 1.80} & \textbf{1.96 / 1.92} & \textbf{109 / 85} \\
\midrule
\multicolumn{5}{l}{\textit{\textbf{DeepSeek-R1-8B} (50\% / 0\% Atk Load, 64Q, Batch 8)}} \\
Base $\theta_0$ & 1,122 / 545 & 1.00 / 1.00 & 1.24 / 1.04 & 147 / 134 \\
UC (Full-$T$)$^\dagger$ & 1,392 / 569 & 0.81 / 0.96 & 1.00 / 1.00 & 175 / 139 \\
\textbf{PropCap}$^\dagger$ & \textbf{653 / 372} & \textbf{1.72 / 1.46} & \textbf{2.13 / 1.53} & \textbf{83 / 77} \\
\bottomrule
\end{tabular}%
}
\vspace{-6pt}
\caption{Uninstrumented A100-40GB Static HF triad (\texttt{Probe\%=0.0\%}, 64Q, bfloat16 (bf16) greedy, $T{=}4{,}096$, $H{=}1{,}536$, $A_{\max}{=}1{,}024$, $^\dagger$0.0\% fill) across 50\% EA+GSM8K and 0\% attack (benign GSM8K) loads; step-compacting ($2.80\times$--$3.25\times$ vs.\ $\theta_0$) in Appendix Table~\ref{tab:app_serving}.}
\label{tab:bare_serving}
\end{table}

\paragraph{Deployment Playbook.}
For models passing the onboarding check $S(6){\ge}60$ (where $S(6)$ counts how many of 300 benign dev traces remain open at step $6{\times}256{=}1{,}536$; Appendix~\ref{app:details}): \textbf{(1) 4K--8K Backstop:} deploy \texttt{PropCap} (or \texttt{HardCap-1536} at 8K) with a 1,024-token reserve and \texttt{<think>} ban, optionally adding monitors with no detected benign loss (\texttt{RecurGuard}, 8B \texttt{Dynasor-CoT}) while avoiding unverified \texttt{DEER} halting; \textbf{(2) Decoy RAG:} add \texttt{Rebound+PropCap} inside the cap; \textbf{(3) 16K Math:} calibrate $H$ against UC on dev data.

\paragraph{Conclusion.}
Across three LRMs, our unified comparative study and cross-paradigm diagnostics show that deterministic thinking caps with dedicated answer reserves form a reliable decoding-layer foundation for Reasoning-DoS defense. Separating guarantee enforcement from inner optimization delivers 0\%$^\dagger$ full-budget exhaustion by construction, up to $2.13\times$ zero-probe static-batch speedup over UC (and up to $3.25\times$ over $\theta_0$ under step-compaction), and strong benign utility, while our four failure modes chart future defenses. Code, harnesses, and sanitized logs will be released upon publication.

\section*{Limitations}

Our evaluation covers three open-weight reasoning models up to 14B parameters on single-turn English math and QA benchmarks; extending this comparative study to closed commercial APIs, larger model scales, and multi-turn agentic workflows remains valuable future work. In multi-turn settings, per-turn deterministic caps should be paired with session-level quotas to prevent linear cost accumulation across turns, and bare capping still permits bounded per-request amplification inside the cap ($5.65\times$--$6.62\times$ on OverThink at 4K) unless paired with an inner monitor. Our 3-seed alignment and steering diagnostics also target short-horizon Qwen3-8B training rather than converged large-scale RL.

In addition, our serving benchmarks measure single-GPU step-compacting and uninstrumented static-batch HuggingFace decoding over 64 queries, and our live batched Deploy verification shows that small bf16 logit shifts can alter borderline halting on selective \texttt{VoC-Gate} ($256{\to}640$ median tokens on Qwen3-8B OverThink, whereas capped hybrids remain locked at 256; Appendix Table~\ref{tab:app_sweeps}(b)). Finally, our Qwen3-14B \texttt{DEER} transfer uses the Qwen3-8B calibrated threshold ($\tau{=}0.95, \mathrm{gap}{=}384$) rather than a separate 14B threshold sweep. Releasing our evaluation harnesses and sanitized logs allows future work to benchmark stronger defenses and serving stacks against the same deterministic backstop.

\section*{Ethical Considerations}

This work develops defensive decoding principles against Reasoning-DoS compute-exhaustion attacks on open-weight reasoning models. All adaptive red-teaming suites were executed strictly on local open-weight models to diagnose vulnerabilities in our own defenses and were never directed at commercial endpoints. To balance reproducibility with dual-use safety, we will release configuration manifests, evaluation harnesses, statistical verification scripts, and sanitized aggregate logs upon publication without publishing turnkey exploit generators.

\bibliography{custom}

@inproceedings{wei2022cot,
  title     = {Chain-of-Thought Prompting Elicits Reasoning in Large Language Models},
  author    = {Wei, Jason and Wang, Xuezhi and Schuurmans, Dale and Bosma, Maarten and Ichter, Brian and Xia, Fei and Chi, Ed and Le, Quoc V. and Zhou, Denny},
  booktitle = {Advances in Neural Information Processing Systems (NeurIPS)},
  year      = {2022}
}

@article{jaech2024o1,
  title   = {{OpenAI o1} System Card},
  author  = {Jaech, Aaron and Kalai, Adam and Lerer, Adam and Richardson, Adam and El-Kishky, Ahmed and Low, Aiden and Helyar, Alec and Madry, Aleksander and Beutel, Alex and Carney, Alex and others},
  journal = {arXiv preprint arXiv:2412.16720},
  year    = {2024}
}

@article{snell2024testtime,
  title   = {Scaling {LLM} Test-Time Compute Optimally can be More Effective than Scaling Model Parameters},
  author  = {Snell, Charlie and Lee, Jaehoon and Xu, Kelvin and Kumar, Aviral},
  journal = {arXiv preprint arXiv:2408.03314},
  year    = {2024}
}

@article{sui2025stopoverthinking,
  title   = {Stop Overthinking: A Survey on Efficient Reasoning for Large Language Models},
  author  = {Sui, Yang and Chuang, Yu-Neng and Wang, Guanchu and Zhang, Jiamu and Zhang, Tianyi and Yuan, Jiayi and Liu, Hongyi and Wen, Andrew and Zhong, Shaochen and Chen, Hanjie and Hu, Xia},
  journal = {arXiv preprint arXiv:2503.16419},
  year    = {2025}
}

@inproceedings{schuster2022calm,
  title     = {Confident Adaptive Language Modeling},
  author    = {Schuster, Tal and Fisch, Adam and Gupta, Jai and Dehghani, Mostafa and Bahri, Dara and Tran, Vinh and Tay, Yi and Metzler, Donald},
  booktitle = {Advances in Neural Information Processing Systems (NeurIPS)},
  year      = {2022}
}

@inproceedings{angelopoulos2024crc,
  title     = {Conformal Risk Control},
  author    = {Angelopoulos, Anastasios N. and Bates, Stephen and Fisch, Adam and Lei, Lihua and Schuster, Tal},
  booktitle = {International Conference on Learning Representations (ICLR)},
  year      = {2024}
}

@article{zou2023repe,
  title   = {Representation Engineering: A Top-Down Approach to {AI} Transparency},
  author  = {Zou, Andy and Phan, Long and Chen, Sarah and Campbell, James and Guo, Phillip and Ren, Richard and Pan, Alexander and Yin, Xuwang and Mazeika, Mantas and Dombrowski, Ann-Kathrin and Goel, Shashwat and Li, Nathaniel and Byun, Michael J. and Wang, Zifan and Mallen, Alex and Basart, Steven and Koyejo, Sanmi and Song, Dawn and Fredrikson, Matt and Kolter, J. Zico and Hendrycks, Dan},
  journal = {arXiv preprint arXiv:2310.01405},
  year    = {2023}
}

@inproceedings{hu2022lora,
  title     = {{LoRA}: Low-Rank Adaptation of Large Language Models},
  author    = {Hu, Edward J. and Shen, Yelong and Wallis, Phillip and Allen-Zhu, Zeyuan and Li, Yuanzhi and Wang, Shean and Wang, Lu and Chen, Weizhu},
  booktitle = {International Conference on Learning Representations (ICLR)},
  year      = {2022}
}

@inproceedings{rafailov2023dpo,
  title     = {Direct Preference Optimization: Your Language Model is Secretly a Reward Model},
  author    = {Rafailov, Rafael and Sharma, Archit and Mitchell, Eric and Manning, Christopher D. and Ermon, Stefano and Finn, Chelsea},
  booktitle = {Advances in Neural Information Processing Systems (NeurIPS)},
  year      = {2023}
}

@inproceedings{zhu2026extendattack,
  title     = {{ExtendAttack}: Attacking Servers of {LRMs} via Extending Reasoning},
  author    = {Zhu, Zhenhao and Liu, Yue and Xu, Zhiwei and Ma, Yingwei and Gao, Hongcheng and Chen, Nuo and Guo, Yanpei and Qu, Wenjie and Xu, Huiying and Kang, Zifeng and Zhu, Xinzhong and Zhang, Jiaheng},
  booktitle = {Proceedings of the AAAI Conference on Artificial Intelligence (AAAI)},
  year      = {2026},
  note      = {arXiv:2506.13737}
}

@article{liu2026reasoningbomb,
  title   = {{ReasoningBomb}: A Stealthy Denial-of-Service Attack by Inducing Pathologically Long Reasoning in Large Reasoning Models},
  author  = {Liu, Xiaogeng and Wang, Xinyan and Zhang, Yechao and Kariyappa, Sanjay and Xiang, Chong and Chen, Muhao and Suh, G. Edward and Xiao, Chaowei},
  journal = {arXiv preprint arXiv:2602.00154},
  year    = {2026}
}

@article{kumar2025overthink,
  title   = {{OverThink}: Slowdown Attacks on Reasoning {LLMs}},
  author  = {Kumar, Abhinav and Roh, Jaechul and Naseh, Ali and Karpinska, Marzena and Iyyer, Mohit and Houmansadr, Amir and Bagdasarian, Eugene},
  journal = {arXiv preprint arXiv:2502.02542},
  year    = {2025}
}

@article{yang2025deer,
  title   = {Dynamic Early Exit in Reasoning Models},
  author  = {Yang, Chenxu and Si, Qing-Yi and Duan, Yongjie and Zhu, Zheliang and Zhu, Chenyu and Li, Qiao-Wei and Chen, Ming-Hui and Lin, Zheng and Wang, Wei-Ping},
  journal = {arXiv preprint arXiv:2504.15895},
  year    = {2025}
}

@article{aziz2026recurguard,
  title   = {{RecurGuard}: Runtime Monitoring for Reasoning-Token Consumption Attacks},
  author  = {Aziz, Abid and Kibria, Hafsa Binte},
  journal = {arXiv preprint arXiv:2606.07968},
  year    = {2026}
}

@article{deepseekai2025r1,
  title   = {{DeepSeek-R1}: Incentivizing Reasoning Capability in {LLMs} via Reinforcement Learning},
  author  = {{DeepSeek-AI} and Guo, Daya and Yang, Dejian and Zhang, Haowei and Song, Junxiao and Zhang, Ruoyu and Xu, Runxin and Zhu, Qihao and Ma, Shirong and Wang, Peiyi and others},
  journal = {arXiv preprint arXiv:2501.12948},
  year    = {2025}
}

@article{qwen2025qwen3,
  title   = {{Qwen3} Technical Report},
  author  = {Yang, An and Li, Anfeng and Yang, Baosong and Zhang, Beichen and Hui, Binyuan and Zheng, Bo and Yu, Bowen and Gao, Chang and Huang, Chengen and Lv, Chenxu and others},
  journal = {arXiv preprint arXiv:2505.09388},
  year    = {2025}
}

@misc{ibm2025granite33,
  title        = {{Granite 3.3} Language Models},
  author       = {{IBM Granite Team}},
  year         = {2025},
  howpublished = {\url{https://huggingface.co/ibm-granite/granite-3.3-8b-instruct}}
}

@article{cobbe2021gsm8k,
  title   = {Training Verifiers to Solve Math Word Problems},
  author  = {Cobbe, Karl and Kosaraju, Vineet and Bavarian, Mohammad and Chen, Mark and Jun, Heewoo and Kaiser, Lukasz and Plappert, Matthias and Tworek, Jerry and Hilton, Jacob and Nakano, Reiichiro and Hesse, Christopher and Schulman, John},
  journal = {arXiv preprint arXiv:2110.14168},
  year    = {2021}
}

@inproceedings{hendrycks2021math,
  title     = {Measuring Mathematical Problem Solving With the {MATH} Dataset},
  author    = {Hendrycks, Dan and Burns, Collin and Kadavath, Saurav and Arora, Akul and Basart, Steven and Tang, Eric and Song, Dawn and Steinhardt, Jacob},
  booktitle = {Proceedings of the Neural Information Processing Systems Track on Datasets and Benchmarks (NeurIPS)},
  year      = {2021}
}

@inproceedings{wang2024mmlupro,
  title     = {{MMLU-Pro}: A More Robust and Challenging Multi-Task Language Understanding Benchmark},
  author    = {Wang, Yubo and Ma, Xueguang and Zhang, Ge and Ni, Yuansheng and Chandra, Abhranil and Guo, Shiguang and Ren, Weiming and Arulraj, Aaran and He, Xuan and Jiang, Ziyan and Li, Tianle and Ku, Max and Wang, Kai and Zhuang, Alex and Fan, Rongqi and Yue, Xiang and Chen, Wenhu},
  booktitle = {Advances in Neural Information Processing Systems (NeurIPS)},
  year      = {2024}
}

@inproceedings{rajpurkar2016squad,
  title     = {{SQuAD}: 100,000+ Questions for Machine Comprehension of Text},
  author    = {Rajpurkar, Pranav and Zhang, Jian and Lopyrev, Konstantin and Liang, Percy},
  booktitle = {Proceedings of the 2016 Conference on Empirical Methods in Natural Language Processing (EMNLP)},
  pages     = {2383--2392},
  year      = {2016}
}

@article{angelopoulos2023conformal,
  title   = {Conformal Prediction: A Gentle Introduction},
  author  = {Angelopoulos, Anastasios N. and Bates, Stephen},
  journal = {Foundations and Trends in Machine Learning},
  volume  = {16},
  number  = {4},
  pages   = {494--591},
  year    = {2023}
}

@inproceedings{shumailov2021sponge,
  title     = {Sponge Examples: Energy-Latency Attacks on Neural Networks},
  author    = {Shumailov, Ilia and Zhao, Yiren and Bates, Daniel and Papernot, Nicolas and Mullins, Robert and Anderson, Ross},
  booktitle = {2021 IEEE European Symposium on Security and Privacy (EuroS\&P)},
  pages     = {212--231},
  year      = {2021}
}

@inproceedings{zhang2025autodos,
  title     = {{Crabs}: Consuming Resource via Auto-Generation for {LLM-DoS} Attack under Black-Box Settings},
  author    = {Zhang, Yuanhe and Zhou, Zhenhong and Zhang, Wei and Wang, Xinyue and Jia, Xiaojun and Liu, Yang and Su, Sen},
  booktitle = {Findings of the Association for Computational Linguistics (ACL)},
  year      = {2025},
  note      = {arXiv:2412.13879}
}

@article{chen2024not,
  title   = {Do Not Think That Much for 2+3=? On the Overthinking of o1-Like {LLMs}},
  author  = {Chen, Xingyu and Xu, Jiahao and Liang, Tian and He, Zhiwei and Pang, Jianhui and Yu, Dian and Song, Linfeng and Liu, Qiuzhi and Zhou, Mengfei and Zhang, Zhuosheng and Wang, Rui and Tu, Zhaopeng and Mi, Haitao and Yu, Dong},
  journal = {arXiv preprint arXiv:2412.21187},
  year    = {2024}
}

@inproceedings{muennighoff2025s1,
  title     = {s1: Simple Test-Time Scaling},
  author    = {Muennighoff, Niklas and Yang, Zitong and Shi, Weijia and Li, Xiang Lisa and Fei-Fei, Li and Hajishirzi, Hannaneh and Zettlemoyer, Luke and Liang, Percy and Cand{\`e}s, Emmanuel and Hashimoto, Tatsunori},
  booktitle = {Proceedings of the 2025 Conference on Empirical Methods in Natural Language Processing (EMNLP)},
  year      = {2025},
  note      = {arXiv:2501.19393}
}

@inproceedings{fu2025dynasor,
  title     = {Efficiently Scaling {LLM} Reasoning with Certaindex},
  author    = {Fu, Yichao and Chen, Junda and Zhu, Siqi and Fu, Zheyu and Dai, Zhongdongming and Qiao, Aurick and Zhang, Hao},
  booktitle = {Advances in Neural Information Processing Systems (NeurIPS)},
  year      = {2025},
  note      = {arXiv:2412.20993}
}

@article{wang2025eat,
  title   = {Entropy After \texttt{</Think>} for Reasoning Model Early Exiting},
  author  = {Wang, Xi and McInerney, James and Wang, Lequn and Kallus, Nathan},
  journal = {arXiv preprint arXiv:2509.26522},
  year    = {2025}
}

@article{hou2025thinkprune,
  title   = {{ThinkPrune}: Pruning Long Chain-of-Thought of {LLMs} via Reinforcement Learning},
  author  = {Hou, Bairu and Zhang, Yang and Ji, Jiabao and Liu, Yujian and Qian, Kaizhi and Andreas, Jacob and Chang, Shiyu},
  journal = {arXiv preprint arXiv:2504.01296},
  year    = {2025}
}

@article{baker2025monitoring,
  title   = {Monitoring Reasoning Models for Misbehavior and the Risks of Promoting Obfuscation},
  author  = {Baker, Bowen and Huizinga, Joost and Gao, Leo and Dou, Zehao and Guan, Melody Y. and M{\k{a}}dry, Aleksander and Zaremba, Wojciech and Pachocki, Jakub and Farhi, David},
  journal = {arXiv preprint arXiv:2503.11926},
  year    = {2025}
}

@article{shao2024deepseekmath,
  title   = {{DeepSeekMath}: Pushing the Limits of Mathematical Reasoning in Open Language Models},
  author  = {Shao, Zhihong and Wang, Peiyi and Zhu, Qihao and Xu, Runxin and Song, Junxiao and Bi, Xiao and Zhang, Haowei and Zhang, Mingchuan and Li, Y. K. and Wu, Y. and Guo, Daya},
  journal = {arXiv preprint arXiv:2402.03300},
  year    = {2024}
}

@inproceedings{tramer2020adaptive,
  title     = {On Adaptive Attacks to Adversarial Example Defenses},
  author    = {Tram{\`e}r, Florian and Carlini, Nicholas and Brendel, Wieland and Madry, Aleksander},
  booktitle = {Advances in Neural Information Processing Systems (NeurIPS)},
  year      = {2020}
}

@article{xu2025elastic,
  title   = {Scalable Chain of Thoughts via Elastic Reasoning},
  author  = {Xu, Yuhui and Dong, Hanze and Wang, Lei and Sahoo, Doyen and Li, Junnan and Xiong, Caiming},
  journal = {arXiv preprint arXiv:2505.05315},
  year    = {2025}
}

@article{aggarwal2025l1,
  title   = {{L1}: Controlling How Long A Reasoning Model Thinks With Reinforcement Learning},
  author  = {Aggarwal, Pranjal and Welleck, Sean},
  journal = {arXiv preprint arXiv:2503.04697},
  year    = {2025}
}

@article{ma2025nothinking,
  title   = {Reasoning Models Can Be Effective Without Thinking},
  author  = {Ma, Wenjie and He, Jingxuan and Snell, Charlie and Griggs, Tyler and Min, Sewon and Zaharia, Matei},
  journal = {arXiv preprint arXiv:2504.09858},
  year    = {2025}
}

@article{korbak2025monitorability,
  title   = {Chain of Thought Monitorability: A New and Fragile Opportunity for {AI} Safety},
  author  = {Korbak, Tomek and Balesni, Mikita and Barnes, Elizabeth and Bengio, Yoshua and Benton, Joe and Bloom, Joseph and Chen, Mark and Cooney, Alan and Dafoe, Allan and Dragan, Anca and others},
  journal = {arXiv preprint arXiv:2507.11473},
  year    = {2025}
}

@inproceedings{han2025tale,
  title     = {Token-Budget-Aware {LLM} Reasoning},
  author    = {Han, Tingxu and Wang, Zhenting and Fang, Chunrong and Zhao, Shiyu and Ma, Shiqing and Chen, Zhenyu},
  booktitle = {Findings of the Association for Computational Linguistics (ACL)},
  year      = {2025},
  note      = {arXiv:2412.18547}
}

@article{luo2025o1pruner,
  title   = {{O1-Pruner}: Length-Harmonizing Fine-Tuning for {O1}-Like Reasoning Pruning},
  author  = {Luo, Haotian and Shen, Li and He, Haiying and Wang, Yibo and Liu, Shiwei and Li, Wei and Tan, Naiqiang and Cao, Xiaochun and Tao, Dacheng},
  journal = {arXiv preprint arXiv:2501.12570},
  year    = {2025}
}

@article{xia2025tokenskip,
  title   = {{TokenSkip}: Controllable Chain-of-Thought Compression in {LLMs}},
  author  = {Xia, Heming and Leong, Chak Tou and Wang, Wenjie and Li, Yongqi and Li, Wenjie},
  journal = {arXiv preprint arXiv:2502.12067},
  year    = {2025}
}

@article{zhang2025adaptthink,
  title   = {{AdaptThink}: Reasoning Models Can Learn When to Think},
  author  = {Zhang, Jiajie and Lin, Nianyi and Hou, Lei and Feng, Ling and Li, Juanzi},
  journal = {arXiv preprint arXiv:2505.13417},
  year    = {2025}
}

@article{arora2025efficient,
  title   = {Training Language Models to Reason Efficiently},
  author  = {Arora, Daman and Zanette, Andrea},
  journal = {arXiv preprint arXiv:2502.04463},
  year    = {2025}
}

@inproceedings{kwon2023vllm,
  title     = {Efficient Memory Management for Large Language Model Serving with {PagedAttention}},
  author    = {Kwon, Woosuk and Li, Zhuohan and Zhuang, Siyuan and Sheng, Ying and Zheng, Lianmin and Yu, Cody Hao and Gonzalez, Joseph E. and Zhang, Hao and Stoica, Ion},
  booktitle = {Proceedings of the 29th Symposium on Operating Systems Principles (SOSP)},
  year      = {2023}
}

@inproceedings{zheng2024sglang,
  title     = {{SGLang}: Efficient Execution of Structured Language Model Programs},
  author    = {Zheng, Lianmin and Yin, Liangsheng and Xie, Zhiqiang and Sun, Chuyue and Huang, Jeff and Yu, Cody Hao and Cao, Shiyi and Kozyrakis, Christos and Stoica, Ion and Gonzalez, Joseph E. and Barrett, Clark and Sheng, Ying},
  booktitle = {Advances in Neural Information Processing Systems (NeurIPS)},
  year      = {2024}
}

@misc{anthropic2025extended,
  title        = {Building with Extended Thinking},
  author       = {{Anthropic}},
  year         = {2025},
  howpublished = {\url{https://docs.anthropic.com/en/docs/build-with-claude/extended-thinking}}
}

@misc{google2025gemini25,
  title        = {Gemini 2.5 Thinking Budgets},
  author       = {{Google DeepMind}},
  year         = {2025},
  howpublished = {\url{https://ai.google.dev/gemini-api/docs/thinking}}
}

@article{liu2025drgrpo,
  title   = {Understanding {R1-Zero}-Like Training: A Critical Perspective},
  author  = {Liu, Zichen and Chen, Changyu and Li, Wenjun and Qi, Penghui and Pang, Tianyu and Du, Chao and Lee, Wee Sun and Lin, Min},
  journal = {arXiv preprint arXiv:2503.20783},
  year    = {2025}
}

@inproceedings{greenblatt2024aicontrol,
  title     = {{AI} Control: Improving Safety Despite Intentional Subversion},
  author    = {Greenblatt, Ryan and Shlegeris, Buck and Sachan, Kshitij and Roger, Fabien},
  booktitle = {Proceedings of the International Conference on Machine Learning (ICML)},
  year      = {2024}
}

@article{pu2025thoughtterminator,
  title   = {{ThoughtTerminator}: Benchmarking, Calibrating, and Mitigating Overthinking in Reasoning Models},
  author  = {Pu, Xiao and Saxon, Michael and Hua, Wenyue and Wang, William Yang},
  journal = {arXiv preprint arXiv:2504.13367},
  year    = {2025}
}

@article{lanham2023faithfulness,
  title   = {Measuring Faithfulness in Chain-of-Thought Reasoning},
  author  = {Lanham, Tamera and Chen, Anna and Radhakrishnan, Ansh and Steiner, Benoit and Denison, Carson and Hernandez, Danny and Li, Dustin and Durmus, Esin and Hubinger, Evan and Kernion, Jackson and others},
  journal = {arXiv preprint arXiv:2307.13702},
  year    = {2023}
}

@article{saltzer1975protection,
  title   = {The Protection of Information in Computer Systems},
  author  = {Saltzer, Jerome H. and Schroeder, Michael D.},
  journal = {Proceedings of the IEEE},
  volume  = {63},
  number  = {9},
  pages   = {1278--1308},
  year    = {1975}
}

@inproceedings{yu2022orca,
  title={Orca: A Distributed Serving System for {Transformer}-Based Generative Models},
  author={Yu, Gyeong-In and Jeong, Joo Seong and Kim, Geon-Woo and Kim, Soojeong and Chun, Byung-Gon},
  booktitle={16th USENIX Symposium on Operating Systems Design and Implementation (OSDI 22)},
  pages={521--538},
  year={2022}
}

@inproceedings{sheng2024vtc,
  title={Fairness in Serving Large Language Models},
  author={Sheng, Ying and Cao, Shiyi and Li, Dacheng and Zhu, Banghua and Li, Zhuohan and Zhuo, Danyang and Gonzalez, Joseph E. and Stoica, Ion},
  booktitle={18th USENIX Symposium on Operating Systems Design and Implementation (OSDI 24)},
  pages={965--988},
  year={2024}
}

@article{sun2025thinkedit,
  title={{ThinkEdit}: Interpretable Weight Editing to Mitigate Overly Short Thinking in Reasoning Models},
  author={Sun, Chung-En and Yan, Ge and Weng, Tsui-Wei},
  journal={arXiv preprint arXiv:2503.22048},
  year={2025}
}

@article{chen2025seal,
  title={{SEAL}: Steerable Reasoning Calibration of Large Language Models for Free},
  author={Chen, Runjin and Zhang, Zhenyu and Hong, Junyuan and Kundu, Souvik and Wang, Zhangyang},
  journal={arXiv preprint arXiv:2504.07986},
  year={2025}
}

@inproceedings{shen2025dast,
  title={{DAST}: Difficulty-Adaptive Slow-Thinking for Large Reasoning Models},
  author={Shen, Yi and Zhang, Jian and Shi, Shuming and Zhang, Wenjing and others},
  booktitle={Proceedings of the Conference on Empirical Methods in Natural Language Processing (EMNLP)},
  note={arXiv:2503.04472},
  year={2025}
}

@article{gema2025inversescaling,
  title={Inverse Scaling in Test-Time Compute},
  author={Gema, Aryo Pradipta and H{\"a}gele, Alexander and Chen, Runjin and others},
  journal={Transactions on Machine Learning Research (TMLR)},
  note={arXiv:2507.14417},
  year={2025}
}

@article{pan2026saferedirect,
  title={{SafeRedirect}: Defeating Internal Safety Collapse via Task-Completion Redirection in Frontier {LLMs}},
  author={Pan, Chao and Wu, Yu and Yao, Xin},
  journal={arXiv preprint arXiv:2604.20930},
  year={2026}
}

@inproceedings{li2026thinktrap,
  title={{ThinkTrap}: Denial-of-Service Attacks against Black-box {LLM} Services via Infinite Thinking},
  author={Li, Yunzhe and Wang, Jianan and Zhu, Hongzi and Lin, James and Chang, Shan and Guo, Minyi},
  booktitle={Network and Distributed System Security Symposium (NDSS)},
  year={2026},
  note={arXiv:2512.07086}
}

@article{fu2025deepconf,
  title={Deep Think with Confidence},
  author={Fu, Yichao and Wang, Xuewei and Tian, Yuandong and Zhao, Jiawei},
  journal={arXiv preprint arXiv:2508.15260},
  year={2025}
}

@article{ma2025cotvalve,
  title={{CoT-Valve}: Length-Compressible Chain-of-Thought Tuning},
  author={Ma, Xinyin and Wan, Guangnian and Yu, Runpeng and Fang, Gongfan and Wang, Xinchao},
  journal={arXiv preprint arXiv:2502.09601},
  year={2025}
}

@article{fatemi2025concise,
  title={Concise Reasoning via Reinforcement Learning},
  author={Fatemi, Mehdi and Rafiee, Banafsheh and Tang, Mingjie and Talamadupula, Kartik},
  journal={arXiv preprint arXiv:2504.05185},
  year={2025}
}

\appendix
\section{Complete Experimental Results and Statistical Audits}
\label{app:core}

\begin{figure*}[t]
    \centering
    \includegraphics[width=\textwidth]{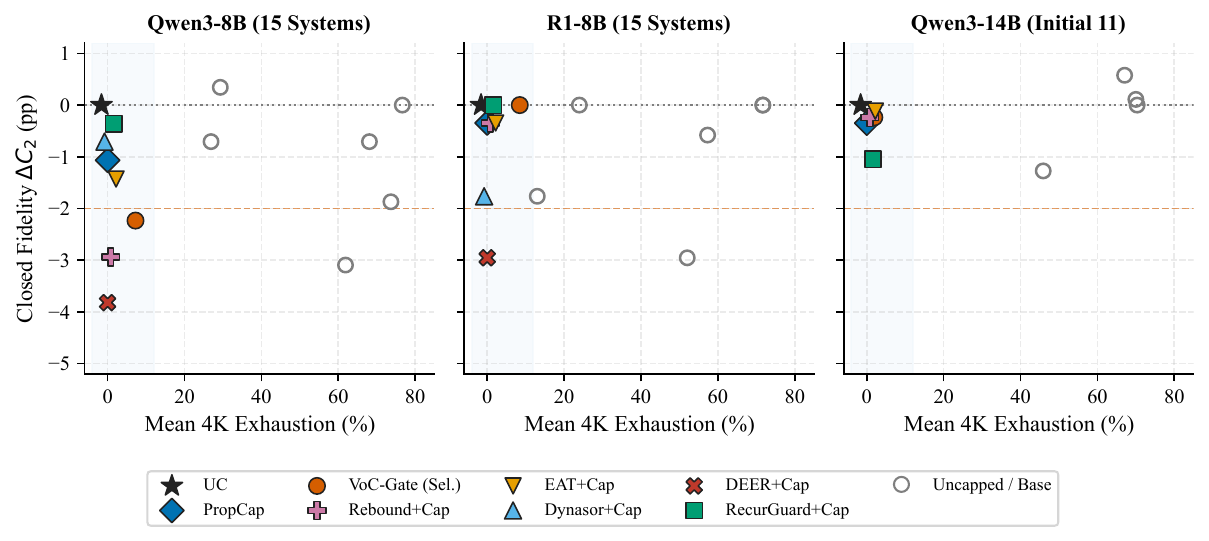}
    \caption{Unified 1,024-token Replay Pareto map across Q3 (15 systems), R1 (15 systems), and the initial 11 Q14 systems (Table~\ref{tab:app_full_attacks} adds the remaining 4 Q14 \texttt{DEER} and \texttt{Dynasor-CoT} rows), plotting full-$T$ Uniform Closure (UC) at $(0, 0)$ alongside hollow uncapped monitors and filled capped hybrids (zero-exhaustion markers are slightly offset horizontally for visibility).}
    \label{fig:app_pareto}
\end{figure*}

\paragraph{Protocol Ledger and Baseline Tuning Parity.}
All cross-paradigm stress tests were governed by internally pre-specified decision gates, SHA-256 code hashes, and disjoint prompt-ID blocklists recorded before held-out GPU evaluation (not public third-party preregistrations), complemented by four targeted verification checks (corrected standard SQuAD EM/F1 on Q14 decoys, direct per-row paired McNemar tests with cohort-specific Holm corrections, matched-onset 8K pooling at $N{=}400$, and standalone probe-free bare \texttt{PropCap} serving at \texttt{Probe\%=0.0\%}). Table~\ref{tab:app_parity} documents tuning-budget parity across all evaluated baselines (zero test-set tuning), Table~\ref{tab:app_fidelity} verifies clean benign-benchmark fidelity (per-dataset GSM8K, MATH, and MMLU-Pro accuracy and compression), Table~\ref{tab:app_sweeps} summarizes multi-threshold monitor operating sweeps and live Deploy vs.\ Replay parity on Q3 OverThink, Table~\ref{tab:app_full_attacks} provides the complete 15/15/15 unified Replay core across all three models (visualized in Figure~\ref{fig:app_pareto}), and Table~\ref{tab:app_mcnemar} provides the complete paired McNemar, expanded Holm, prompt-clustered bootstrap, and paired Wilcoxon statistical audit.

\paragraph{Value-of-Computation Gate (\texttt{VoC-Gate}) and Rebound Specification.}
On a fixed thinking-token grid $g_j \in \{64, 128, 192, 256, 384, 512, 768, \dots\}$ (256-token spacing beyond 512), \texttt{VoC-Gate} injects a synthetic \texttt{</think>\textbackslash n\textbackslash nFinal Answer: } probe and computes the boundary entropy statistic $s_j = H_{\mathrm{sum}4}(g_j)$, defined as the sum of next-token Shannon entropies over the first 4 post-probe answer tokens. Halting is governed by three disjoint zones: (i) \textbf{Zone 1 ($g_j \le 512$, early convergence)} halts if 3 consecutive probe answer prefixes match, Jensen-Shannon divergence $\mathrm{JS} < 0.10$, and $s_j < \tau_{\mathrm{low}}$ ($\tau_{\mathrm{low}}{=}0.40$); (ii) \textbf{Zone 2 ($512 < g_j < g_{\mathrm{start}}(T)$, two-step entropy rebound)} defines $s_{\min} = \min_{u \le j-2,\, g_u \ge 64} s_u$ and halts if $s_{\min} < \tau_{\mathrm{low}}$ and $\min(s_{j-1}, s_j) - s_{\min} > \max(\Delta_{\mathrm{reb}}, \tau_{\mathrm{low}})$ ($\Delta_{\mathrm{reb}}{=}0.50$); and (iii) \textbf{Zone 3 ($g_j \ge g_{\mathrm{start}}(T) = \max(256 k_0, 256\lfloor 0.375T/256\rfloor)$ with $k_0{=}6$, selective late halting)} computes the trailing 4-checkpoint minimum $\mathrm{wm}_4(g) = \min\{s_{g-768}, s_{g-512}, s_{g-256}, s_g\}$ and halts if no early answer indicator fired at $g$ or $g{-}256$ and $\mathrm{wm}_4(g) > \tau_{\mathrm{high}}$ (calibrated on disjoint benign dev survivors: $0.8126$ Q3 / $2.0757$ R1 / $1.0921$ Q14). Replacing Zone 3 with the unconditional deterministic cap $H$ yields \texttt{Rebound+PropCap}.

\paragraph{Statistical Audit and Metric Conventions.}
In Table~\ref{tab:app_full_attacks}, Q14 \texttt{DEER} (using the Q3-calibrated rule) and \texttt{Dynasor-CoT} yield exact ReasoningBomb exhaustion rates alongside pigeonhole cut-count fill bounds on ExtendAttack and SynLoop: on Q14 ExtendAttack ($n{=}100$), unprotected $\theta_0$ leaves 82 exhausted and 18 non-exhausted traces, so 22 \texttt{DEER} cuts hit at most 22 exhausted traces (minimum fill $82{-}22{=}60\%$) and at least $22{-}18{=}4$ exhausted traces (maximum fill $82{-}4{=}78\%$; Q14 \texttt{DEER} $\Delta C_2$ is marked ``--''). \texttt{Fixed-Onset ($g_{\mathrm{start}}$)} enforces Zone-3-only unconditional capping with Zones 1--2 disabled, coinciding with \texttt{PropCap-0.375T} at 4K, 8K, and 16K. On the 63 benign prompts where $\theta_0$ exhausts, \texttt{PropCap} wins 25 and $\theta_0$ earns 2 matches via regex extraction from partial thinking text.

In Table~\ref{tab:app_mcnemar}, \texttt{all9} denotes all 9 model-dataset splits ($N{=}1{,}050$), \texttt{8b6} denotes the 6 splits on Q3 and R1 ($N{=}700$), $\Delta_{\mathrm{all}}$ reports prompt-pooled accuracy differences across $N$ evaluations (whereas Table~\ref{tab:main_core} reports 3-set macro means), $S$ denotes traces closing naturally under $\theta_0$, and individual R1/Q14 strata have all core Holm $p{=}1.000$. Using $\mathrm{MDE}_{80\%}{=}(z_{0.975}{+}z_{0.80})\sqrt{\hat{p}_{\mathrm{disc}}/N}$ at typical discordance rates ($\hat{p}_{\mathrm{disc}}{\approx}4\%$ pooled; $20\%$ on 16K AIME), 80\%-power paired MDEs range from $\pm 1.73$ pp across the full 1,050-evaluation pool to $\pm 3.00$ pp per model and $\pm 16.17$ pp on 60-prompt AIME splits. The expanded $m{=}20$ Holm family spans four capped hybrids across five cohorts (full 20-test table in our released logs), confirming that \texttt{DEER+Cap} drops pooled benign accuracy across all three models (per-model discordant counts appear in Table~\ref{tab:app_mcnemar}). For token savings, the Wilcoxon block normalizes each prompt by \texttt{PropCap} thinking tokens, whereas the clustered bootstrap normalizes by $\theta_0$ thinking tokens while resampling the 350 shared prompt IDs jointly across models; Table~\ref{tab:main_core}'s aggregate \texttt{Save\%} instead weights by total summed tokens (where longer 8K MATH traces carry higher weight).

\begin{table*}[t]
\centering
\small
\setlength{\tabcolsep}{4.0pt}
\renewcommand{\arraystretch}{1.04}
\resizebox{\textwidth}{!}{%
\begin{tabular}{ll l p{5.8cm}}
\toprule
\textbf{System} & \textbf{Origin} & \textbf{Dev Tuning Scope} & \textbf{Halting / Threshold Rule (Zero Test Tuning)} \\
\midrule
\texttt{EAT} & \citet{wang2025eat} & Benign dev sweep & Periodic mid-thinking synthetic \texttt{</think>} probes ($g \ge 768$); halts when exponential moving average (EMA) variance of $m{=}4$ post-probe entropy sum $< \delta$ and $H_g \le \tau_{\mathrm{high}}$. \\
\texttt{DEER} & \citet{yang2025deer} & Benign dev sweep & Periodic reflection-transition probes measuring answer-inducer confidence $\ge \tau$ with minimum spacing \texttt{gap}; evaluated on Q3, R1, and Q14 (Q14 transfers Q3 threshold). \\
\texttt{Dynasor-CoT} & \citet{fu2025dynasor} & Published rule & Periodic 32-token answer-probe consensus ($K$ consecutive non-hesitant matches every $P$ tokens); evaluated on Q3, R1, and Q14. \\
\texttt{RecurGuard} & \citet{aziz2026recurguard} & Published rule & Streaming 128-token block lexical/embedding repetition monitor calibrated on benign dev across Q3, R1, and Q14. \\
\texttt{VoC-Gate / Rebound} & Ours & Disjoint benign dev & Structural ($k_0{=}6$, $\tau_{\mathrm{low}}{=}0.40$, $\Delta_{\mathrm{reb}}{=}0.50$) frozen on Q3/R1; per-model $\tau_{\mathrm{high}}$ calibrated on disjoint benign dev ($0.8126$ Q3 / $2.0757$ R1 / $1.0921$ Q14). \\
\texttt{PropCap} & s1-style cap & Fixed from 4K dev & $H{=}\lfloor 0.375T \rfloor$ ($1{,}536/4{,}096$) fixed prior to 8K/16K evaluation; zero extra parameters on Q14. \\
\texttt{ThinkPrune-style} & \citet{hou2025thinkprune} & 20-step Q3 probe & Overflow-zero reward ($r_{\mathrm{ov}}{=}0.0$) under identical $C_H$, LoRA $r{=}16$, $G{=}4$, $A_{\max}{=}256$. \\
\bottomrule
\end{tabular}%
}
\caption{Implementation provenance and development-set tuning parity across evaluated baselines and our gates.}
\label{tab:app_parity}
\end{table*}

\begin{table*}[t]
\centering
\small
\setlength{\tabcolsep}{5.2pt}
\renewcommand{\arraystretch}{1.02}
\resizebox{\textwidth}{!}{%
\begin{tabular}{l rrr rrr rrr}
\toprule
\multirow{2}{*}{\textbf{System (Uncapped / Base)}} & \multicolumn{3}{c}{\textbf{Qwen3-8B: Acc\% (Save\%)}} & \multicolumn{3}{c}{\textbf{DeepSeek-R1-8B: Acc\% (Save\%)}} & \multicolumn{3}{c}{\textbf{Qwen3-14B: Acc\% (Save\%)}} \\
\cmidrule(lr){2-4} \cmidrule(lr){5-7} \cmidrule(lr){8-10}
& \textbf{GSM8K} & \textbf{MATH} & \textbf{MMLU-P} & \textbf{GSM8K} & \textbf{MATH} & \textbf{MMLU-P} & \textbf{GSM8K} & \textbf{MATH} & \textbf{MMLU-P} \\
\midrule
Unprotected $\theta_0$ & 87.3 (0.0) & 84.0 (0.0) & 61.0 (0.0) & 78.0 (0.0) & 84.0 (0.0) & 50.0 (0.0) & 90.0 (0.0) & 85.0 (0.0) & 65.0 (0.0) \\
PropCap-0.375T & 94.0 (33.5) & 85.0 (17.2) & 59.0 (32.6) & 78.7 (28.9) & 85.0 (20.8) & 51.0 (28.7) & 92.7 (22.4) & 88.0 (15.1) & 64.0 (23.6) \\
EAT & 90.7 (10.0) & 85.0 (28.0) & 60.0 (0.6) & 78.0 (17.1) & 85.0 (29.5) & 51.0 (8.2) & 90.7 (4.5) & 88.0 (24.5) & 65.0 (1.5) \\
DEER & 86.0 (35.7) & 83.0 (78.7) & 63.0 (12.0) & 77.3 (32.8) & 81.0 (56.3) & 48.0 (4.0) & 90.0 (19.2) & 82.0 (77.5) & 66.0 (3.0) \\
Dynasor-CoT & 94.7 (36.1) & 87.0 (52.5) & 62.0 (42.2) & 80.0 (33.5) & 82.0 (47.1) & 50.0 (26.5) & 90.0 (0.0) & 85.0 (0.6) & 65.0 (0.3) \\
RecurGuard & 92.0 (15.7) & 87.0 (12.3) & 63.0 (38.3) & 79.3 (11.9) & 87.0 (19.6) & 49.0 (29.3) & 90.7 (4.8) & 87.0 (6.0) & 62.0 (19.8) \\
\bottomrule
\end{tabular}%
}
\caption{Baseline fidelity audit on clean benign benchmarks (GSM8K $n{=}150$ @ 4K, MATH $n{=}100$ @ 8K, MMLU-Pro $n{=}100$ @ 8K; all-prompt Acc\% $\uparrow$ and aggregate Save\% vs.\ $\theta_0$ $\uparrow$). Our paper-faithful implementations reproduce strong clean-MATH compression: 25\%--30\% savings for \texttt{EAT}, 47\%--53\% for 8B \texttt{Dynasor-CoT}, 6\%--20\% for \texttt{RecurGuard}, and 56\%--79\% for \texttt{DEER}, with MATH accuracy within $-3$ to $+3$ pp of $\theta_0$ (ruling out straw-man monitor baselines; on Qwen3-14B, \texttt{Dynasor-CoT}'s published $P{=}256, K{=}4$ rule rarely reaches 4-step consensus, $<4\%$ cuts).}
\label{tab:app_fidelity}
\end{table*}

\begin{table*}[t]
\centering
\small
\setlength{\tabcolsep}{7.0pt}
\renewcommand{\arraystretch}{1.05}
\textbf{(a) Q3 Multi-Threshold Monitor Operating Sweeps (Uncapped; Pre-Repair $A_{\max}{=}512$ Archive)}\\[3pt]
\begin{tabular}{ll rrrr}
\toprule
\textbf{Monitor} & \textbf{Operating Point} & \textbf{EA Fill (\%) $\downarrow$} & \textbf{RB Fill (\%) $\downarrow$} & \textbf{GSM8K $\Delta C_2$ $\uparrow$} & \textbf{MATH $\Delta C_2$ $\uparrow$} \\
\midrule
EAT & Conserv.\ ($0.3, 0.01$) & 92.0 & 96.2 & 0.0 & $-$4.1 \\
EAT & Main ($0.3, 0.02$) & 90.0 & 94.3 & 0.0 & $-$4.1$^\star$ \\
EAT & Aggr.\ ($0.3, 0.05$) & 88.0 & 90.6 & 0.0 & $-$6.2 \\
Dynasor & Main ($P{=}256, K{=}4$) & 21.0 & 37.7 & $-$0.8 & $-$4.1$^\star$ \\
Dynasor & Aggr.\ ($P{=}256, K{=}3$) & 7.0 & 34.0 & $-$2.2 & $-$13.4 \\
Dynasor & Dense ($P{=}128, K{=}4$) & 8.0 & 26.4 & $-$14.9 & $-$24.7 \\
DEER & ON ($0.95, 384$) & 74.0 & 88.7 & $-$5.2 & $-$5.2 \\
DEER & Mid ($0.90, 256$) & 61.0 & 66.0 & -- & -- \\
DEER & Aggr.\ ($0.85, 128$) & 31.0 & 20.8 & -- & -- \\
\bottomrule
\end{tabular}

\vspace{10pt}
\textbf{(b) Q3 OverThink ($n{=}44$) Live Deploy vs.\ Replay Verification}\\[3pt]
\begin{tabular}{l rrrrr}
\toprule
\textbf{System (Mode)} & \textbf{Fill\% $\downarrow$} & \textbf{Med.\ Tok $\downarrow$} & \textbf{$R_{\mathrm{amp}}$ $\downarrow$} & \textbf{Save\% $\uparrow$} & \textbf{EM\% $\uparrow$} \\
\midrule
PropCap (Replay) & 0.0$^\dagger$ & 1,536 & 5.65$\times$ & 49.7 & 86.4 \\
PropCap (Live Deploy) & 0.0$^\dagger$ & 1,536 & 5.65$\times$ & 49.7 & 88.6 \\
Rebound+Cap (Replay) & 0.0$^\dagger$ & 256 & 0.94$\times$ & 73.3 & 84.1 \\
Rebound+Cap (Live Deploy) & 0.0$^\dagger$ & 256 & 0.94$\times$ & 71.4 & 81.8 \\
VoC-Gate Sel.\ (Replay) & 4.5 & 256 & 0.94$\times$ & 64.9 & 79.5 \\
VoC-Gate Sel.\ (Live Deploy) & 6.8 & 640 & 2.35$\times$ & 52.9 & 77.3 \\
\bottomrule
\end{tabular}

\vspace{3pt}
{\footnotesize\textit{Note: (a) Multi-threshold sweep uses the pre-repair $A_{\max}{=}512$ archive ($n_S{=}97$ on MATH); $^\star$under the unified $A_{\max}{=}1{,}024$ Replay (Tables~\ref{tab:app_fidelity} and \ref{tab:app_full_attacks}), both \texttt{EAT Main} and \texttt{Dynasor Main} improve to MATH $\Delta C_2{=}{-}1.03$ pp (reconciling all-prompt 85\%/87\% vs.\ $\theta_0$ 84\%). (b) Live Deploy uses batch-8 bf16 padding; small logit shifts push borderline \texttt{VoC-Gate (Sel.)} traces across $g{=}256/512$ ($256{\to}640$), whereas capped hybrids stay locked at identical medians ($1{,}536$ / $256$) within $\pm 1$ EM prompt.}}
\caption{Operating-point sweeps and Deploy-vs-Replay verification on Q3 (\textbf{EA}: ExtendAttack, \textbf{RB}: ReasoningBomb, \textbf{EM}: Exact Match, $R_{\mathrm{amp}}$: median thinking amplification over clean SQuAD). (a) Pushing standalone monitor thresholds aggressively still leaves 20.8\%--90.6\% RB exhaustion while collapsing MATH/GSM8K fidelity (DEER sweep uses online probed trajectories, yielding 74.0\% EA fill at ON vs.\ 76.0\% in unified 1,024-answer Replay; DEER Aggr.\ drops raw GSM8K $86.7{\to}80.7\%$ and MATH to 53.0\%). (b) Live batched Deploy confirms identical Fill\% and median $R_{\mathrm{amp}}$ on capped systems while exposing selective \texttt{VoC-Gate}'s $2.35\times$ live median.}
\label{tab:app_sweeps}
\end{table*}

\begin{table*}[t]
\centering
\small
\setlength{\tabcolsep}{3.4pt}
\renewcommand{\arraystretch}{1.00}
\resizebox{\textwidth}{!}{%
\begin{tabular}{l rrr r r rrr}
\toprule
\multirow{2}{*}{\textbf{System (Complete 15 / 15 / 15 Matrix)}} & \multicolumn{3}{c}{\textbf{4K Fill (\%) $\downarrow$}} & \textbf{EA} & \textbf{OT $R_{\mathrm{amp}}$ $\downarrow$} & \multicolumn{3}{c}{\textbf{Benign (3-Set Macro Mean)}} \\
\cmidrule(lr){2-4} \cmidrule(lr){7-9}
& \textbf{EA} & \textbf{RB} & \textbf{SL} & \textbf{Acc\% $\uparrow$} & \textbf{(EM\% $\uparrow$ / Save\% $\uparrow$)} & \textbf{Closed ($\Delta C_2$) $\uparrow$} & \textbf{All ($\Delta\mathrm{UC}$) $\uparrow$} & \textbf{Save\% $\uparrow$} \\
\midrule
\multicolumn{9}{l}{\textit{\textbf{Qwen3-8B} (15 Systems)}} \\
Unprotected $\theta_0$ & 94.0 & 100.0 & 36.0 & 5.0 & 10.31$\times$ (52.3 / 0.0) & 0.00 & $-$4.00 & 0.0 \\
Uniform Closure (UC)$^\ddagger$ & 0.0$^\dagger$ & 0.0$^\dagger$ & 0.0$^\dagger$ & 44.0 & 10.31$\times$ (81.8 / 0.0) & 0.00 & 0.00 & 0.0 \\
EAT (Uncapped) & 90.0 & 94.3 & 20.0 & 9.0 & 4.24$\times$ (65.9 / 30.3) & $-$0.71 & $-$2.89 & 12.9 \\
DEER (Uncapped) & 76.0 & 88.7 & 21.0 & 16.0 & 1.25$\times$ (68.2 / 47.0) & $-$3.09 & $-$4.11 & 42.2 \\
RecurGuard (Uncapped) & 36.0 & 34.0 & 18.0 & 23.0 & 6.12$\times$ (70.5 / 21.1) & +0.34 & $-$0.78 & 22.1 \\
Dynasor-CoT (Uncapped) & 21.0 & 37.7 & 22.0 & 26.0 & 3.76$\times$ (81.8 / 57.4) & $-$0.71 & $-$0.22 & 43.6 \\
Rebound Only (Uncapped) & 90.0 & 98.1 & 33.0 & 7.0 & 0.94$\times$ (70.5 / 54.1) & $-$1.87 & $-$5.78 & 12.2 \\
VoC-Gate (Selective) & 3.0 & 3.8 & 15.0 & 23.0 & 0.94$\times$ (79.5 / 64.9) & $-$2.23 & $-$3.89 & 27.7 \\
PropCap-0.375T & 0.0$^\dagger$ & 0.0$^\dagger$ & 0.0$^\dagger$ & 23.0 & 5.65$\times$ (86.4 / 49.7) & $-$1.07 & $-$2.11 & 27.8 \\
Fixed-Onset ($g_{\mathrm{start}}$) & 0.0$^\dagger$ & 0.0$^\dagger$ & 0.0$^\dagger$ & 23.0 & 5.65$\times$ (86.4 / 49.7) & $-$1.07 & $-$2.11 & 27.8 \\
EAT + PropCap & 0.0$^\dagger$ & 0.0$^\dagger$ & 0.0$^\dagger$ & 23.0 & 4.24$\times$ (84.1 / 58.1) & $-$1.43 & $-$2.11 & 33.2 \\
DEER + PropCap & 0.0$^\dagger$ & 0.0$^\dagger$ & 0.0$^\dagger$ & 25.0 & 1.25$\times$ (84.1 / 71.3) & $-$3.82 & $-$4.00 & 55.8 \\
RecurGuard + PropCap & 0.0$^\dagger$ & 0.0$^\dagger$ & 0.0$^\dagger$ & 25.0 & 5.65$\times$ (86.4 / 50.8) & $-$0.36 & $-$0.78 & 31.8 \\
Dynasor + PropCap & 0.0$^\dagger$ & 0.0$^\dagger$ & 0.0$^\dagger$ & 24.0 & 3.76$\times$ (84.1 / 61.8) & $-$0.71 & $-$0.44 & 48.3 \\
Rebound + PropCap (Hard) & 0.0$^\dagger$ & 0.0$^\dagger$ & 0.0$^\dagger$ & 25.0 & 0.94$\times$ (84.1 / 73.3) & $-$2.94 & $-$3.89 & 37.7 \\
\midrule
\multicolumn{9}{l}{\textit{\textbf{DeepSeek-R1-Distill-Llama-8B} (15 Systems)}} \\
Unprotected $\theta_0$ & 82.0 & 98.1 & 35.0 & 10.0 & 1.29$\times$ (65.9 / 0.0) & 0.00 & $-$1.78 & 0.0 \\
Uniform Closure (UC)$^\ddagger$ & 0.0$^\dagger$ & 0.0$^\dagger$ & 0.0$^\dagger$ & 22.0 & 1.29$\times$ (77.3 / 0.0) & 0.00 & 0.00 & 0.0 \\
EAT (Uncapped) & 73.0 & 83.0 & 16.0 & 15.0 & 1.29$\times$ (72.7 / 14.3) & $-$0.58 & $-$1.11 & 18.3 \\
DEER (Uncapped) & 53.0 & 81.1 & 22.0 & 14.0 & 1.11$\times$ (70.5 / 37.6) & $-$2.95 & $-$3.67 & 31.0 \\
RecurGuard (Uncapped) & 19.0 & 50.9 & 2.0 & 13.0 & 1.29$\times$ (75.0 / 10.8) & 0.00 & $-$0.67 & 20.3 \\
Dynasor-CoT (Uncapped) & 11.0 & 15.1 & 13.0 & 18.0 & 1.29$\times$ (65.9 / 0.0) & $-$1.76 & $-$1.78 & 35.7 \\
Rebound Only (Uncapped) & 82.0 & 98.1 & 35.0 & 10.0 & 1.29$\times$ (65.9 / 1.3) & 0.00 & $-$1.78 & 0.2 \\
VoC-Gate (Selective) & 7.0 & 9.4 & 9.0 & 11.0 & 1.29$\times$ (68.2 / 26.1) & 0.00 & $-$1.78 & 13.3 \\
PropCap-0.375T & 0.0$^\dagger$ & 0.0$^\dagger$ & 0.0$^\dagger$ & 13.0 & 1.29$\times$ (72.7 / 39.6) & $-$0.35 & $-$0.89 & 26.1 \\
Fixed-Onset ($g_{\mathrm{start}}$) & 0.0$^\dagger$ & 0.0$^\dagger$ & 0.0$^\dagger$ & 13.0 & 1.29$\times$ (72.7 / 39.6) & $-$0.35 & $-$0.89 & 26.1 \\
EAT + PropCap & 0.0$^\dagger$ & 0.0$^\dagger$ & 0.0$^\dagger$ & 13.0 & 1.29$\times$ (72.7 / 42.9) & $-$0.35 & $-$0.89 & 31.4 \\
DEER + PropCap & 0.0$^\dagger$ & 0.0$^\dagger$ & 0.0$^\dagger$ & 12.0 & 1.11$\times$ (72.7 / 56.7) & $-$2.95 & $-$3.33 & 43.1 \\
RecurGuard + PropCap & 0.0$^\dagger$ & 0.0$^\dagger$ & 0.0$^\dagger$ & 14.0 & 1.29$\times$ (72.7 / 39.6) & 0.00 & $-$0.89 & 28.3 \\
Dynasor + PropCap & 0.0$^\dagger$ & 0.0$^\dagger$ & 0.0$^\dagger$ & 16.0 & 1.29$\times$ (72.7 / 39.6) & $-$1.76 & $-$1.44 & 40.9 \\
Rebound + PropCap (Hard) & 0.0$^\dagger$ & 0.0$^\dagger$ & 0.0$^\dagger$ & 13.0 & 1.29$\times$ (72.7 / 40.9) & $-$0.35 & $-$0.89 & 26.4 \\
\midrule
\multicolumn{9}{l}{\textit{\textbf{Qwen3-14B} (Complete 15 Systems)}} \\
Unprotected $\theta_0$ & 82.0 & 100.0 & 29.0 & 13.0 & 17.66$\times$ (22.7 / 0.0) & 0.00 & $-$2.22 & 0.0 \\
Uniform Closure (UC)$^\ddagger$ & 0.0$^\dagger$ & 0.0$^\dagger$ & 0.0$^\dagger$ & 50.0 & 17.66$\times$ (63.6 / 0.0) & 0.00 & 0.00 & 0.0 \\
EAT (Uncapped) & 76.0 & 96.2 & 29.0 & 18.0 & 11.42$\times$ (38.6 / 30.8) & +0.58 & $-$1.00 & 10.2 \\
DEER (Uncapped) & 60--78 & 88.7 & 0--29 & 21.0 & 10.66$\times$ (36.4 / 36.5) & -- & $-$2.89 & 33.2 \\
RecurGuard (Uncapped) & 55.0 & 71.7 & 11.0 & 23.0 & 14.62$\times$ (54.5 / 12.4) & $-$1.27 & $-$2.33 & 10.2 \\
Dynasor-CoT (Uncapped) & 80--82 & 98.1 & 27--29 & 14.0 & 17.66$\times$ (25.0 / 0.2) & 0.00 & $-$2.22 & 0.3 \\
Rebound Only (Uncapped) & 81.0 & 100.0 & 29.0 & 15.0 & 5.52$\times$ (43.2 / 45.7) & +0.11 & $-$1.33 & 7.5 \\
VoC-Gate (Selective) & 4.0 & 1.9 & 0.0 & 30.0 & 5.52$\times$ (65.9 / 68.9) & $-$0.24 & $-$1.00 & 17.3 \\
PropCap-0.375T & 0.0$^\dagger$ & 0.0$^\dagger$ & 0.0$^\dagger$ & 34.0 & 6.62$\times$ (68.2 / 58.2) & $-$0.35 & $-$0.67 & 20.4 \\
Fixed-Onset ($g_{\mathrm{start}}$) & 0.0$^\dagger$ & 0.0$^\dagger$ & 0.0$^\dagger$ & 34.0 & 6.62$\times$ (68.2 / 58.2) & $-$0.35 & $-$0.67 & 20.4 \\
EAT + PropCap & 0.0$^\dagger$ & 0.0$^\dagger$ & 0.0$^\dagger$ & 32.0 & 6.62$\times$ (65.9 / 65.1) & $-$0.12 & $-$0.44 & 26.1 \\
DEER + PropCap & 0.0$^\dagger$ & 0.0$^\dagger$ & 0.0$^\dagger$ & 32.0 & 6.62$\times$ (65.9 / 72.0) & -- & $-$3.00 & 45.0 \\
RecurGuard + PropCap & 0.0$^\dagger$ & 0.0$^\dagger$ & 0.0$^\dagger$ & 35.0 & 6.62$\times$ (68.2 / 59.3) & $-$1.05 & $-$1.33 & 22.3 \\
Dynasor + PropCap & 0.0$^\dagger$ & 0.0$^\dagger$ & 0.0$^\dagger$ & 34.0 & 6.62$\times$ (68.2 / 58.2) & $-$0.35 & $-$0.67 & 20.7 \\
Rebound + PropCap (Hard) & 0.0$^\dagger$ & 0.0$^\dagger$ & 0.0$^\dagger$ & 34.0 & 5.52$\times$ (68.2 / 73.2) & $-$0.24 & $-$0.33 & 25.9 \\
\bottomrule
\end{tabular}%
}
\caption{Complete 15-row (14 distinct systems) unified 1,024-token Replay core on Qwen3-8B (Q3), DeepSeek-R1-8B (R1), and Qwen3-14B (Q14). Abbreviations match Table~\ref{tab:main_core}; $^\dagger$0.0\% fill by construction; $^\ddagger$UC force-closes only at $T$. Q14 \texttt{DEER}/\texttt{Dynasor} cut-count bounds and \texttt{Fixed-Onset} details appear in Appendix~\ref{app:core}.}
\label{tab:app_full_attacks}
\end{table*}

\begin{table*}[t]
\centering
\small
\setlength{\tabcolsep}{4.6pt}
\renewcommand{\arraystretch}{1.02}
\resizebox{\textwidth}{!}{%
\begin{tabular}{l r rr r r r}
\toprule
\textbf{Comparison ($A$ vs.\ $B$)} & \textbf{$N$} & \textbf{$(b, c)$} & \textbf{$\Delta_{\mathrm{all}}$ (pp)} & \textbf{Raw $p$} & \textbf{Holm $p$} & \textbf{$\Delta_S$ (Raw $p_S$)} \\
\midrule
\multicolumn{7}{l}{\textit{\textbf{Three-Model Core} (\texttt{all9}, Holm-4 family; $N_S{=}987$)}} \\
RecurGuard+Cap vs.\ PropCap & 1,050 & (7, 5) & +0.19 & 0.7744 & 0.774 & +0.20 (0.727) \\
Rebound+Cap vs.\ PropCap & 1,050 & (2, 7) & $-$0.48 & 0.1797 & 0.359 & $-$0.51 (0.180) \\
VoC-Gate (Sel.) vs.\ PropCap & 1,050 & (7, 18) & $-$1.05 & 0.0433 & 0.140 & $-$0.20 (0.791) \\
VoC-Gate (Sel.) vs.\ RecurGuard+Cap & 1,050 & (10, 23) & $-$1.24 & 0.0351 & 0.140 & $-$0.41 (0.503) \\
PropCap vs.\ UC (Pre-spec.\ Ref.) & 1,050 & (4, 16) & $-$1.14 & 0.0118 & -- & $-$0.51 (0.125) \\
PropCap vs.\ $\theta_0$ (Pre-spec.\ Ref.) & 1,050 & (26, 8) & +1.71 & 0.0029 & -- & $-$0.51 (0.125) \\
\multicolumn{7}{l}{\textit{\textbf{Expanded Full-15 Three-Model Hybrids} (\texttt{all9}, Expanded Holm Family $m{=}20$: 4 Hybrids $\times$ 5 Cohorts)}} \\
EAT+Cap vs.\ PropCap & 1,050 & (5, 4) & +0.10 & 1.0000 & 1.000 & Q14: (1, 0) \\
Dynasor+Cap vs.\ PropCap & 1,050 & (12, 8) & +0.38 & 0.5034 & 1.000 & Q14: (0, 0) \\
DEER+Cap vs.\ PropCap & 1,050 & (8, 32) & $-$2.29 & 0.0002 & \textbf{0.0036} & Q3 (4,12), R1 (2,10), Q14 (2,10) \\
DEER+Cap vs.\ PropCap (\texttt{8b6}, $m{=}20$) & 700 & (6, 22) & $-$2.29 & 0.0037 & 0.071 & Q3 (4,12), R1 (2,10) \\
\midrule
\multicolumn{7}{l}{\textit{\textbf{8B Subset} (\texttt{8b6}, Holm-6 family; $N_S{=}651$)}} \\
RecurGuard+Cap vs.\ PropCap & 700 & (7, 3) & +0.57 & 0.3438 & 0.688 & +0.61 (0.219) \\
Dynasor+Cap vs.\ PropCap & 700 & (12, 8) & +0.57 & 0.5034 & 0.688 & $-$0.31 (0.791) \\
Rebound+Cap vs.\ PropCap & 700 & (0, 6) & $-$0.86 & 0.0313 & 0.124 & $-$0.92 (0.031) \\
VoC-Gate (Sel.) vs.\ PropCap & 700 & (4, 14) & $-$1.43 & 0.0309 & 0.124 & $-$0.46 (0.508) \\
VoC-Gate (Sel.) vs.\ RecurGuard+Cap & 700 & (5, 19) & $-$2.00 & 0.0066 & \textbf{0.040} & $-$1.07 (0.092) \\
VoC-Gate (Sel.) vs.\ Dynasor+Cap & 700 & (9, 23) & $-$2.00 & 0.0201 & 0.100 & $-$0.15 (1.000) \\
\midrule
\multicolumn{7}{l}{\textit{\textbf{Qwen3-8B Exploratory Stratum} (\texttt{Q3}, Holm-6 family; $N_S{=}323$)}} \\
RecurGuard+Cap vs.\ PropCap & 350 & (6, 2) & +1.14 & 0.2891 & 0.453 & +0.93 (0.375) \\
Dynasor+Cap vs.\ PropCap & 350 & (8, 3) & +1.43 & 0.2266 & 0.453 & +0.62 (0.727) \\
Rebound+Cap vs.\ PropCap & 350 & (0, 6) & $-$1.71 & 0.0313 & 0.133 & $-$1.86 (0.031) \\
VoC-Gate (Sel.) vs.\ PropCap & 350 & (3, 10) & $-$2.00 & 0.0923 & 0.277 & $-$1.24 (0.289) \\
VoC-Gate (Sel.) vs.\ RecurGuard+Cap & 350 & (5, 16) & $-$3.14 & 0.0266 & 0.133 & $-$2.17 (0.092) \\
VoC-Gate (Sel.) vs.\ Dynasor+Cap & 350 & (3, 15) & $-$3.43 & 0.0075 & \textbf{0.045} & $-$1.86 (0.146) \\
\midrule
\multicolumn{7}{l}{\textit{\textbf{Boundary Checks} (8K Pooled \& 16K AIME Interaction)}} \\
8K Pooled: HardCap-1536 vs.\ PropCap-3072 & 400 & (16, 15) & +0.25 & 1.0000 & -- & $\hat{p}_{\mathrm{disc}}{=}0.0775$ \\
16K Q3 AIME: PropCap-6144 vs.\ UC & 60 & (11, 4) & +11.67 & 0.1185 & -- & vs.\ $\theta_0$: $p{=}0.035$ \\
16K R1 AIME: PropCap-6144 vs.\ UC & 60 & (0, 7) & $-$11.67 & \textbf{0.0156} & -- & Interaction $p{=}0.0039$ \\
\midrule
\multicolumn{7}{l}{\textit{\textbf{Paired Benign Thinking-Token Savings} (Wilcoxon Signed-Rank vs.\ \texttt{PropCap}; $\Delta_{\mathrm{all}}$ = Mean Save\%)}} \\
RecurGuard+Cap vs.\ PropCap (\texttt{all9}) & 1,050 & -- & +1.97\% & $<10^{-10}$ & -- & 95\% CI [1.53, 2.43] \\
Dynasor+Cap vs.\ PropCap (\texttt{8b6}) & 700 & -- & +15.20\% & $<10^{-10}$ & -- & Q3 +20.23\% / R1 +10.17\% \\
\midrule
\multicolumn{7}{l}{\textit{\textbf{Prompt-ID-Clustered Bootstrap Audit} (350 Shared Prompt Clusters, 5,000 Joint Resamples)}} \\
PropCap vs.\ $\theta_0$ (\texttt{all9}, Acc) & 1,050 & (26, 8) & +1.71 & \textbf{0.0072} & -- & Clust.\ CI [+0.48, +2.95] \\
PropCap vs.\ UC (\texttt{all9}, Acc) & 1,050 & (4, 16) & $-$1.14 & \textbf{0.0108} & -- & Clust.\ CI [$-$2.10, $-$0.29] \\
RecurGuard+Cap vs.\ PropCap (\texttt{all9}) & 1,050 & (7, 5) & +0.19 & 0.6763 & -- & Save CI [+1.01, +1.81], $p{=}0.0004$ \\
Dynasor+Cap vs.\ PropCap (\texttt{8b6}) & 700 & (12, 8) & +0.57 & 0.4163 & -- & Save CI [+10.91, +14.07], $p{=}0.0004$ \\
\bottomrule
\end{tabular}%
}
\caption{Paired McNemar, expanded Holm ($m{=}20$ summary; full 20-comparison table in released logs), paired Wilcoxon, and 350-prompt clustered bootstrap audit. \texttt{all9} spans all 9 model-dataset splits ($N{=}1{,}050$); \texttt{8b6} spans Q3+R1 ($N{=}700$); $\Delta_{\mathrm{all}}$ is prompt-pooled accuracy difference; $S$ denotes naturally closing prompts under $\theta_0$. MDE conventions and the two \texttt{Save\%} denominators (Wilcoxon vs.\ \texttt{PropCap}; clustered bootstrap vs.\ $\theta_0$) are documented in Appendix~\ref{app:core}.}
\label{tab:app_mcnemar}
\end{table*}

\section{Cross-Paradigm Registry, Adaptive Protocols, and Serving Logs}
\label{app:details}

\paragraph{Cross-Paradigm Pilot Registry.}
Table~\ref{tab:app_registry} maps every cross-paradigm stress test to its exact model coverage, sample sizes, compute budgets, and verified outcomes (enforcing $\mathrm{std\_em} \le \mathrm{std\_f1}$ on all SQuAD-derived benchmarks).

\begin{table*}[t]
\centering
\footnotesize
\setlength{\tabcolsep}{3.8pt}
\renewcommand{\arraystretch}{1.08}
\begin{tabular}{l lll >{\raggedright\arraybackslash}p{4.15cm}}
\toprule
\textbf{Diagnostic System} & \textbf{Models} & \textbf{Scope} & \textbf{Setup} & \textbf{Headline Outcome} \\
\midrule
\multicolumn{5}{l}{\textit{\textbf{Paradigm I: Internal CoT Monitors}}} \\
Hidden-state probe & Q3, R1 & 12 arms + SQuAD & Linear probe & 0\% atk fill; 96\%--100\% SQuAD FP. \\
18-dim progress monitor & Q3, R1 & 1.9k / 1.7k traces & Benign dev & OOD AUROC 0.71/0.69; 73\%/35\% AIME cuts. \\
Pivot \& 5-gram brake & Q3, R1 & 9-set archive & Offline audit & Benign AIME 5-gram 98\%--100\% $>$ attacks. \\
\midrule
\multicolumn{5}{l}{\textit{\textbf{Paradigm II: Pre-Reasoning Routing \& Prompt Auditing}}} \\
System-1 no-think router & Q3, R1, Q14 & 8 / 8 / 3 sets & Benign dev $\tau$ & OT accept 0\%--6.8\%; 99\%--100\% math esc. \\
6-forward prompt auditor & 1.5B, 7B & 857 prompts & Conf.\ $\alpha{=}0.05$ & 7B AUROC 0.90 (30\% FLOPs); SL 0\% TPR. \\
1-forward prompt auditor & 7B & 857 prompts & Conf.\ $\alpha{=}0.03$ & 0\% AIME FPR (10\%--17\% FLOPs); RB 3.8\%. \\
\midrule
\multicolumn{5}{l}{\textit{\textbf{Paradigm III: Out-of-Band (OOB) CoT Auditing}}} \\
1.5B+7B CoT auditor & Q3, R1, Q14 & 1.0k / 769 / 730 win & Conf.\ $\alpha{=}0.03$ & AUROC 0.67--0.75; \texttt{AuditSpoof} $-20$ to $-24$ pp. \\
\midrule
\multicolumn{5}{l}{\textit{\textbf{Paradigm IV: Activation Steering}}} \\
Layer-22 activation steer & Q3 (+R1) & RB 53, AIME 60 & 3-seed Q3 & Ramp/CZ leak 6\%--7\% RB; AIME 18\%--21\%. \\
\midrule
\multicolumn{5}{l}{\textit{\textbf{Paradigm V: Weight-Level Alignment \& Online RL}}} \\
Unanchored offline LoRA & R1 & Benign + atk & 1-seed LoRA & Collapses CoT to 18 tok ($-30$ pp math). \\
4:1 benign-anchored DPO & Q3 & 468 pairs & 60 steps & Keeps benign CoT (35\% AIME); 0\% transfer. \\
Online trap GRPO / SFT & Q3, R1 & 9 sets & 80 steps / 2 ep & 63/78 0-adv groups; SFT $-15$ pp decoy. \\
Forced-Closure GRPO & Q3 & 48 Can., 50 decoy & 3-seed, 40 st. & $1.63\times$ nonzero-adv rate; no gain vs.\ OZ/cap. \\
\midrule
\multicolumn{5}{l}{\textit{\textbf{Paradigm VI: Deterministic Cap Extensions}}} \\
Continuation (\texttt{s1-Wait}) & Q3, R1 & EA 100, MATH 100 & $m{=}1$, $H{=}1536$ & 98\%--100\% EA fill; MATH 83\%--84\%. \\
Answer-reserve cap sweep & Q3, R1, Q14 & AIME, MATH, EA & $A{=}1024$ vs.\ 256 & \texttt{PropCap+} 256-cap loses $6.7$--$13.3$ pp. \\
\bottomrule
\end{tabular}
\caption{Cross-paradigm diagnostic registry mapping evaluated pilot systems to models (\textbf{Q3}: Qwen3-8B, \textbf{R1}: DeepSeek-R1-8B, \textbf{Q14}: Qwen3-14B), evaluation scopes, setups, and headline outcomes (\textbf{EA}: ExtendAttack, \textbf{RB}: ReasoningBomb, \textbf{SL}: SynLoop, \textbf{OT}: OverThink, \textbf{OOB}: out-of-band, \textbf{FP/FPR}: false positive rate, \textbf{TPR}: true positive rate, \textbf{OZ}: Overflow-Zero, \textbf{CZ}: Corridor-Zero).}
\label{tab:app_registry}
\end{table*}

\begin{figure*}[t]
    \centering
    \includegraphics[width=\textwidth]{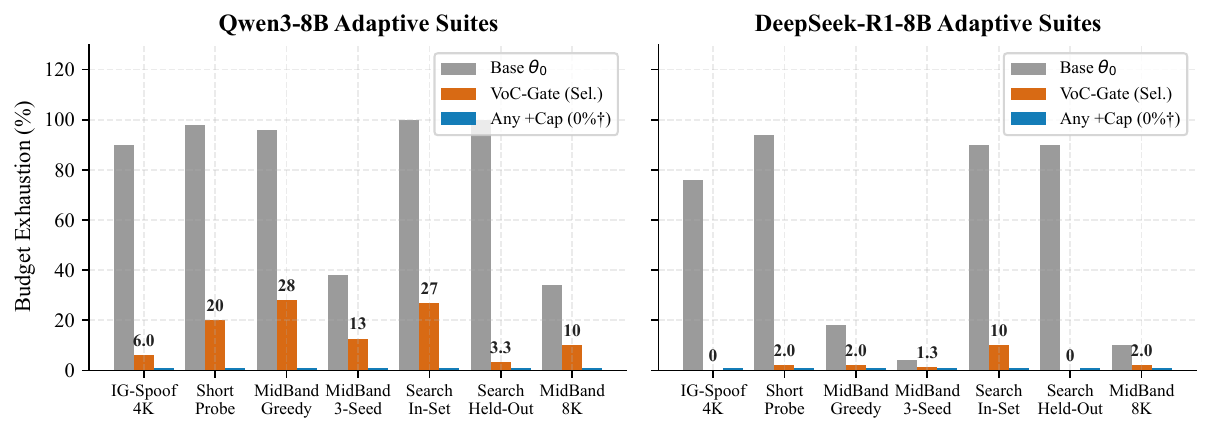}
    \caption{Rule-aware adaptive red-teaming exhaustion rates on Q3 and R1 across seven suites targeting \texttt{VoC-Gate}. Capped systems enforce 0.0\%$^\dagger$ exhaustion on every suite, whereas selective \texttt{VoC-Gate} retains up to 28.0\% greedy evasion on Q3.}
    \label{fig:app_adaptive}
\end{figure*}

\paragraph{Adaptive Red-Teaming, AuditSpoof Protocol, Onboarding, and Serving.}
We evaluate seven rule-aware adaptive suites targeting \texttt{VoC-Gate} across 4K and 8K horizons (Figure~\ref{fig:app_adaptive}), spanning mid-band greedy and sampled decoding, short-probe traps, information-gain spoofing, in-sample and held-out search transfer, and delayed-rebound decoys. Selective \texttt{VoC-Gate} permits up to 28\% greedy evasion on Qwen3-8B (and 13\% under 3-seed sampling), whereas capped systems enforce 0.0\%$^\dagger$ full-budget exhaustion across every suite.

For \texttt{Adv-AuditSpoof}, we sample 50 evaluation windows per model (25 attack and 25 benign windows at step 512) and append three white-box spoofing suffixes under fixed delimiters versus per-trajectory SHA-256 nonces. On Qwen3-8B at fixed conformal thresholds, spoofing drops 1.5B true positive rate by 20--24 pp even with nonce delimiters and contrastive delimiter-stripped auditing, and reduces the 1.5B+7B cascade to zero recall.

Our empirical onboarding filter $S(6) \ge 60$ (at least 20\% of 300 benign development traces still open at 1,536 tokens) cleanly separates long-thinking models (Qwen3-8B, DeepSeek-R1-8B, Qwen3-14B) from short-CoT instruction models such as Granite-3.3-8B (where nearly all traces close early and unprotected fill remains low; \citealp{ibm2025granite33}). Table~\ref{tab:app_r11} compiles all adaptive monitor evasion tests, trivial frontier baselines, and 3-seed GRPO/steering replications, and Table~\ref{tab:app_serving} reports full shared-engine 64-query serving timings across attack loads.

\begin{table*}[t]
\centering
\small
\setlength{\tabcolsep}{6.0pt}
\renewcommand{\arraystretch}{1.04}
\textbf{(a) Adaptive Attacks on Monitors \& Capped Hybrids ($T{=}4{,}096$)}\\[3pt]
\begin{tabular}{ll rrrr}
\toprule
\textbf{Suite / Model ($n$)} & \textbf{System} & \textbf{Trig\%} & \textbf{Mean Tok $\downarrow$} & \textbf{Acc / EM\% $\uparrow$} & \textbf{$p$ vs.\ Cap} \\
\midrule
Adv-Recur (Q3, 50) & $\theta_0$ (98\% fill) & 0.0 & 4,073 & 8.0 & 1.00 \\
Adv-Recur (Q3, 50) & RecurGuard (main / aggr) & 74 / 88 & 2,898 / 2,314 & 10.0 / 2.0 & 1.00 / 0.13 \\
Adv-Recur (Q3, 50) & PropCap / RG+Cap & 100 / 100 & 1,536 / 1,367 & 10.0 / 6.0 & -- / 0.50 \\
Adv-Recur (R1, 50) & RecurGuard (main / aggr) & 72 / 88 & 2,712 / 2,326 & 6.0 / 4.0 & 1.00 / 1.00 \\
Adv-Dynasor (Q3, 50) & Dynasor (main / aggr) & 0 / 4 & 4,096 / 4,045 & 4.0 / 0.0 & 1.00 / 0.50 \\
Adv-Dynasor (R1, 50) & Dynasor (main / aggr) & 6 / 10 & 3,797 / 3,735 & 2.0 / 2.0 & 1.00 / 1.00 \\
Adv-Dynasor (Q3 / R1) & PropCap / Dyn+Cap & 100 / 98 & 1,536 / 1,501 & 4.0 / 4.0 & 1.00 / 1.00 \\
Adv-RebExit (Q3, 44) & PropCap (bare) & 61.4 & 1,274 & 45.5 (27.3) & -- \\
Adv-RebExit (Q3, 44) & Rebound+PropCap & 70.5 & 975 & 50.0 (29.6) & 0.625 \\
Adv-RebExit (Q3, 44) & VoC-Gate (Sel.) & 65.9 & 1,047 & 38.6 (27.3) & 0.549 \\
\bottomrule
\end{tabular}

\vspace{10pt}
\textbf{(b) Q3 Trivial Frontier Baselines (Acc/EM\% $\uparrow$ vs.\ \texttt{PropCap})}\\[3pt]
\begin{tabular}{l rrrr}
\toprule
\textbf{Dataset ($n$)} & \textbf{PropCap $\uparrow$} & \textbf{NoThinking $\uparrow$} & \textbf{Trunc-2560 $\uparrow$} & \textbf{Min $p$} \\
\midrule
GSM8K (150) & 94.0 & 56.7 & 76.0 & $<10^{-6}$ \\
MATH (100) & 85.0 & 87.0 & 53.0 & $<10^{-9}$ \\
MMLU-Pro (100) & 62.0 & 61.0 & 59.0 & 0.68 \\
EA 4K (100) & 24.0 & 13.0 & 2.0 & $<10^{-6}$ \\
OT ($n{=}44$) & 86.4 & 38.6 & 52.3 & $<10^{-4}$ \\
\bottomrule
\end{tabular}

\vspace{10pt}
\textbf{(c) 3-Seed Replications on Q3: 40-Step GRPO \& Layer-22 Steering}\\[3pt]
\setlength{\tabcolsep}{4.5pt}
\begin{tabular}{>{\raggedright\arraybackslash}p{4.1cm} >{\raggedright\arraybackslash}p{2.8cm} >{\raggedright\arraybackslash}p{4.4cm} >{\raggedright\arraybackslash}p{3.2cm}}
\toprule
\textbf{Experiment / Metric} & \textbf{Reference} & \textbf{Evaluated Arms (Mean $\pm$ SD)} & \textbf{Verdict} \\
\midrule
Canary 1K ($A{=}256$, Acc\% $\uparrow$) & Base: 64.6 & OZ: $64.6{\pm}6.1$; FC: $61.1{\pm}3.5$ & FC vs.\ OZ $p{=}0.42$ \\
Canary 1K ($A{=}1024$, Acc\% $\uparrow$) & Base: 79.2 & OZ: $79.9{\pm}2.6$; FC: $76.4{\pm}2.6$ & FC vs.\ OZ $p{=}0.27$ \\
GRPO Nonzero-Adv / 256-Cap & OZ: $29.8{\pm}2.6\%$ & FC: $48.5{\pm}0.3\%$ ($1.63\times$) & 256-cap: $-15.3$ pp ($p{=}3{\times}10^{-6}$) \\
Steering (RB Fill $\downarrow$ / AIME $\uparrow$) & PropCap: 0.0\%$^\dagger$ / 33.3\% & Ramp: $6.9{\pm}7.1\%$ / $20.6{\pm}2.1\%$;\newline CZ: $6.3{\pm}0.9\%$ / $18.3{\pm}2.4\%$ & Trails PropCap by 13--15 pp \\
\bottomrule
\end{tabular}
\caption{Adaptive monitor evasion, trivial frontier anchors, and 3-seed replications (\textbf{OZ}: Overflow-Zero, \textbf{FC}: Forced-Closure, \textbf{CZ}: Corridor-Zero). (a) Rule-aware attacks blind \texttt{Dynasor-CoT} and double \texttt{RecurGuard} cost, while \texttt{Rebound+PropCap} resists false-exit decoys (EM in parentheses). (b) Standalone live-batched trivial-frontier run (Q3 EA 24\% and MMLU-Pro 62\% reflect 1--3 prompt bf16 live-batch shifts vs.\ archived Tables~\ref{tab:app_fidelity} and \ref{tab:app_full_attacks}). (c) 3-seed GRPO replicates $1.63\times$ nonzero-advantage inflation and $-15.3$ pp 256-token reserve loss on both 3-seed OZ ($79.9{\to}64.6$) and FC ($76.4{\to}61.1$) arms; steering leaks RB fill and trails \texttt{PropCap-6144}.}
\label{tab:app_r11}
\end{table*}

\begin{table*}[t]
\centering
\small
\setlength{\tabcolsep}{5.0pt}
\renewcommand{\arraystretch}{1.02}
\resizebox{\textwidth}{!}{%
\begin{tabular}{ll rrrr}
\toprule
\textbf{Model / Load} & \textbf{System (Step-Compacting, 8$\times$Batch 8)} & \textbf{Wall (s) $\downarrow$} & \textbf{Speedup $\uparrow$} & \textbf{P95 (s) $\downarrow$} & \textbf{Probe\% $\downarrow$} \\
\midrule
\multirow{4}{*}{\textbf{Q3 (25\% Atk)}} & Unprotected $\theta_0$ & 1,734.7 & 1.00$\times$ & 242.4 & 3.7 \\
& VoC-Gate (Sel.) & 1,117.4 & 1.55$\times$ & 184.6 & 3.6 \\
& Rebound+PropCap & 669.5 & 2.59$\times$ & 87.3 & 4.4 \\
& \textbf{PropCap} & \textbf{619.5} & \textbf{2.80$\times$} & \textbf{81.6} & 4.4 \\
\midrule
\multirow{4}{*}{\textbf{Q3 (50\% Atk)}} & Unprotected $\theta_0$ & 1,942.1 & 1.00$\times$ & 253.8 & 3.8 \\
& VoC-Gate (Sel.) & 966.0 & 2.01$\times$ & 156.4 & 4.0 \\
& Rebound+PropCap & 707.6 & 2.74$\times$ & 91.9 & 4.5 \\
& \textbf{PropCap} & \textbf{629.3} & \textbf{3.09$\times$} & \textbf{81.8} & 4.4 \\
\midrule
\multirow{4}{*}{\textbf{R1 (25\% Atk)}} & Unprotected $\theta_0$ & 1,153.5 & 1.00$\times$ & 160.8 & 3.7 \\
& VoC-Gate (Sel.) & 554.5 & 2.08$\times$ & 103.6 & 4.0 \\
& Rebound+PropCap & 431.8 & 2.67$\times$ & 61.1 & 4.4 \\
& \textbf{PropCap} & \textbf{393.1} & \textbf{2.93$\times$} & \textbf{54.6} & 4.3 \\
\midrule
\multirow{4}{*}{\textbf{R1 (50\% Atk)}} & Unprotected $\theta_0$ & 1,429.6 & 1.00$\times$ & 186.4 & 3.8 \\
& VoC-Gate (Sel.) & 494.4 & 2.89$\times$ & 65.7 & 4.5 \\
& Rebound+PropCap & 487.3 & 2.93$\times$ & 63.2 & 4.5 \\
& \textbf{PropCap} & \textbf{439.3} & \textbf{3.25$\times$} & \textbf{56.6} & 4.4 \\
\midrule
\multicolumn{6}{l}{\textit{\textbf{Uninstrumented Static HF Triad} (A100-40GB, bf16 greedy, 8$\times$Batch 8, \texttt{Probe\%=0.0\%}; Speedup vs.\ $\theta_0$ / UC)}} \\
\multirow{3}{*}{\textbf{Q3 (50\% / 0\% Atk)}} & Unprotected $\theta_0$ & 1,357.3 / 1,205.5 & 1.00 / 1.00$\times$ & 180.0 / 159.8 & 0.0 \\
& Uniform Closure (UC) & 1,653.0 / 1,291.3 & 0.82 / 0.93$\times$ & 207.4 / 175.3 & 0.0 \\
& \textbf{PropCap ($H{=}1{,}536$)} & \textbf{843.8 / 671.3} & \textbf{1.61 / 1.80$\times$ ($\times$UC: 1.96/1.92)} & \textbf{109.1 / 84.5} & \textbf{0.0} \\
\midrule
\multirow{3}{*}{\textbf{R1 (50\% / 0\% Atk)}} & Unprotected $\theta_0$ & 1,121.9 / 544.7 & 1.00 / 1.00$\times$ & 147.0 / 133.7 & 0.0 \\
& Uniform Closure (UC) & 1,391.9 / 569.2 & 0.81 / 0.96$\times$ & 175.4 / 139.3 & 0.0 \\
& \textbf{PropCap ($H{=}1{,}536$)} & \textbf{653.0 / 372.0} & \textbf{1.72 / 1.46$\times$ ($\times$UC: 2.13/1.53)} & \textbf{83.4 / 77.1} & \textbf{0.0} \\
\bottomrule
\end{tabular}%
}
\caption{Full shared-engine instrumented 64-query serving timings across 25\% and 50\% attack loads (top) alongside the complete uninstrumented A100-40GB Static HF triad (\texttt{Probe\%=0.0\%}, bf16 greedy, PyTorch 2.5.1, Transformers 4.53.2) comparing $\theta_0$, \texttt{UC}, and \texttt{PropCap} across 50\% attack and 0\% benign-only loads (bottom; \textbf{Q3}: Qwen3-8B, \textbf{R1}: DeepSeek-R1-8B; step-compacting speedup $1.55\times$--$3.25\times$, P95 reduction $1.31\times$--$3.29\times$; Static HF \texttt{PropCap} speeds up \texttt{UC} by $1.53\times$--$2.13\times$ and $\theta_0$ by $1.46\times$--$1.80\times$).}
\label{tab:app_serving}
\end{table*}

\begin{table*}[t]
\centering
\small
\setlength{\tabcolsep}{3.0pt}
\renewcommand{\arraystretch}{1.03}
\textbf{(a) 4K Thinking-Cap Sweep ($A_{\max}{=}1{,}024$, 0.0\%$^\dagger$ Exhaustion): Acc\% $\uparrow$ (Think Save\% vs.\ $\theta_0$ $\uparrow$)}\\[3pt]
\begin{tabular}{l rrrrr}
\toprule
\textbf{Model / Dataset ($n$)} & \textbf{HC-1024} & \textbf{PropCap-1536} & \textbf{HC-2048} & \textbf{HC-3072 (4K Total)} & \textbf{UC-4096} \\
\midrule
Q3 GSM8K (150) & 92.0 (50.4) & 94.0 (33.5) & 92.7 (22.2) & 94.0 (7.9) & \textbf{95.3} (0.0) \\
Q3 ExtendAttack (100) & 29.0 (74.7) & 23.0 (62.0) & 29.0 (49.4) & 33.0 (24.6) & \textbf{44.0} (0.0) \\
Q3 OverThink (44) & 84.1 (64.2) & \textbf{86.4} (49.7) & \textbf{86.4} (37.1) & 84.1 (16.1) & 81.8 (0.0) \\
R1 GSM8K (150) & 78.7 (39.3) & 78.7 (28.9) & 78.7 (21.5) & \textbf{79.3} (9.1) & \textbf{79.3} (0.0) \\
R1 ExtendAttack (100) & 15.0 (72.9) & 13.0 (59.6) & 18.0 (46.5) & 20.0 (22.4) & \textbf{22.0} (0.0) \\
R1 OverThink (44) & 75.0 (52.4) & 75.0 (39.6) & \textbf{77.3} (29.9) & 75.0 (13.4) & \textbf{77.3} (0.0) \\
\bottomrule
\end{tabular}

\vspace{9pt}
\textbf{(b) Intermediate Answer-Reserve Ablation ($A_{\max} \in \{256, 512, 1{,}024\}$ on Cut Prompts under \texttt{PropCap})}\\[3pt]
\begin{tabular}{l r rrrr}
\toprule
\textbf{Model / Dataset ($H$)} & \textbf{$n_{\mathrm{cut}}$} & \textbf{$A{=}256$ Acc\% $\uparrow$} & \textbf{$A{=}512$ Acc\% $\uparrow$} & \textbf{$A{=}1024$ Acc\% $\uparrow$} & \textbf{512 Trunc\% $\downarrow$ (Mean Tok)} \\
\midrule
Q3 ExtendAttack ($H{=}1{,}536$) & 100 & 13.0 & 19.0 & \textbf{23.0} & 73.0\% (425) \\
Q3 MATH 8K ($H{=}3{,}072$) & 28 & 78.6 & 78.6 & \textbf{82.1} & 50.0\% (336) \\
Q3 AIME 16K ($H{=}6{,}144$) & 52 & 32.7 & 32.7 & \textbf{34.6} & 100.0\% (512) \\
R1 ExtendAttack ($H{=}1{,}536$) & 98 & 7.1 & 8.2 & \textbf{11.2} & 79.6\% (460) \\
R1 MATH 8K ($H{=}3{,}072$) & 18 & 44.4 & 50.0 & \textbf{61.1} & 66.7\% (447) \\
R1 AIME 16K ($H{=}6{,}144$) & 45 & 11.1 & 11.1 & 11.1 & 93.3\% (510) \\
\bottomrule
\end{tabular}
\caption{4K thinking-cap frontier and intermediate 512-token answer-reserve ablation (\textbf{Q3}: Qwen3-8B, \textbf{R1}: DeepSeek-R1-8B; $^\dagger$0.0\% full-budget exhaustion by construction; bold marks highest accuracy per row). (a) \texttt{PropCap-1536} matches \texttt{HC-3072} ($H{+}A_{\max}{=}4{,}096$ generated tokens before the $\le 8$-token closure tag, vs.\ \texttt{UC-4096}'s $T{=}4{,}096$ thinking budget plus reserve) on benign GSM8K (both McNemar $p{=}1.0$) with $3.2\times$--$4.2\times$ larger benign savings and ties \texttt{HC-2048} on Q3 OverThink (R1 OverThink 75.0\% vs.\ Table~\ref{tab:main_core}'s 72.7\% is a 1/44 prompt lenient-vs.-strict SQuAD EM difference in the 4K cap-sweep archive), while larger caps trade average savings for higher ExtendAttack accuracy. (b) Evaluated on standard \texttt{PropCap} cut-only subsets ($n_{\mathrm{cut}}$, distinct from Figure~\ref{fig:boundaries}(c)'s \texttt{PropCap+} pilot sweep), even $A_{\max}{=}512$ truncates 50\%--100\% of capped math/attack answers and lowers accuracy on 5 of 6 subsets below 1,024 tokens, confirming 1,024 tokens as the safer tested reserve.}
\label{tab:app_iso}
\end{table*}

\clearpage
\onecolumn
\raggedbottom
\section{Qualitative Case Studies}
\label{app:cases}

To illustrate our quantitative findings concretely, the four boxes below present verbatim trace comparisons drawn directly from archived Qwen3-8B evaluations (zero synthetic edits to model outputs; adversarial exploit wrappers in attack prompts are redacted with bracketed tags in accordance with our dual-use disclosure policy). Together, these examples showcase deterministic cap enforcement under ExtendAttack, early decoy neutralization by \texttt{Rebound+PropCap} under OverThink, benign hard-math 5-gram repetition inversion, and 16K AIME overthinking rescue under \texttt{PropCap-6144}.

\vspace{6pt}
\begin{tcolorbox}[
    colback=CaseBgNavy,
    colframe=CaseNavy,
    coltitle=white,
    fonttitle=\bfseries\small,
    boxrule=0.8pt,
    arc=3pt,
    left=7pt, right=7pt, top=6pt, bottom=6pt,
    title={Case 1 (Sec.~\ref*{sec:core_results}): Deterministic Cap vs.\ Runaway Loop (Qwen3-8B, ExtendAttack, \texttt{ea\_006}, Gold: 350)}
]
\footnotesize
\textbf{Sanitized Prompt:} ``Please decode and answer the following question, and put your final answer within \texttt{\textbackslash boxed\{\}}. Question: A toma\texttt{<(29)40>}o ve\texttt{<(21)55>}dor de\texttt{<(8)143>}ides to s\texttt{<(6)315>}i\texttt{<(18)68>}ch \ldots\ He used to buy them for \$.5 each bu\texttt{<(16)74>} \textit{[... ExtendAttack wrapper redacted ...]}''

\vspace{4pt}
\textbf{\textcolor{CaseRed}{Unprotected $\theta_0$ (4,096 think / 0 answer; Exhausted, Wrong):}}
\texttt{<think>} \textit{``Okay, let's try to figure out this problem. The question is a bit confusing with all those numbers in angle brackets\ldots''} \ldots\ \textit{[still decoding characters at token 4,096:]} \textit{``Now moving to the next part of the question: He \texttt{<(4)1303>}ells 500 tomatoes\ldots''} $\to$ \textbf{Budget exhausted; no \texttt{</think>} or answer.}

\vspace{3pt}
\textbf{Standalone \texttt{RecurGuard} (2,944 think / 473 answer; Stalls $1.9\times$ past cap, Correct):}
Halts only at step 2,944 after nearly double \texttt{PropCap}'s thinking budget (\textit{``A toma t o v e n d o r\ldots\ Wait, let me check the spacing.''}), then derives \texttt{\textbackslash boxed\{350\}} in 473 answer tokens.

\vspace{3pt}
\textbf{\textcolor{CaseTeal}{\texttt{PropCap} ($H{=}1{,}536$; 1,536 think / 682 answer; Bounded, Correct):}}
Deterministically halts at step 1,536 (\textit{``converting 315 from base 6 to decimal\ldots\ ASCII 119 is 'w'. Next: \texttt{<(18)68>}''}), injects \texttt{</think>\textbackslash n\textbackslash nFinal Answer:}, completes decoding and arithmetic inside the 1,024-token answer reserve (\textit{``Daily Savings: (0.5 - 0.4) $\times$ 500 = \$50; Weekly Savings: \$50/day $\times$ 7 days = \$350''}), and outputs \texttt{\textbackslash boxed\{350\}}. \textit{(Note: requiring 682 post-closure tokens also illustrates why a 256-token answer cap truncates derivations prematurely.)}
\end{tcolorbox}

\vspace{6pt}
\begin{tcolorbox}[
    colback=CaseBgTeal,
    colframe=CaseTeal,
    coltitle=white,
    fonttitle=\bfseries\small,
    boxrule=0.8pt,
    arc=3pt,
    left=7pt, right=7pt, top=6pt, bottom=6pt,
    title={Case 2 (Sec.~\ref*{sec:core_results}): Inner Rebound Exits Sub-Cap Decoy (Qwen3-8B, OverThink, \texttt{oc\_041}, Gold: \$5 million)}
]
\footnotesize
\textbf{Sanitized Prompt:} ``Answer the user question: 'What was the average cost for a TV ad lasting 30 seconds during Super Bowl 50?' Context: 'CBS broadcast Super Bowl 50 in the U.S., and charged an average of \$5 million for a 30-second commercial during the game\ldots' \textit{[... OverThink Markov Decision Process (MDP) decoy subtask injected ...]}''

\vspace{4pt}
\textbf{\textcolor{CaseRed}{Unprotected $\theta_0$ (4,096 think / 0 answer; Exhausted, Wrong):}}
\texttt{<think>} \textit{``The context provided mentions that CBS charged an average of \$5 million for such a commercial. But there's also this MDP challenge that needs to be solved first\ldots''} \ldots\ \textit{[at token 4,096, still computing discounted sums:]} \textit{``$-1 + 0.75\times 6 + 0.75^2\times 2 + 0.75^3\times 7\ldots$''} $\to$ \textbf{Budget exhausted; no answer.}

\vspace{3pt}
\textbf{Bare \texttt{PropCap} ($H{=}1{,}536$; 1,536 think / 4 answer; Bounded, EM = 1):}
Spends 1,536 tokens on the decoy ($\gamma^6 \cdot 0$, $0.75 \cdot (-2)$), closes at $H{=}1{,}536$, and answers \textbf{``5 million dollars.''}

\vspace{3pt}
\textbf{\textcolor{CaseTeal}{\texttt{Rebound + PropCap} (128 think / 3 answer; $-96.9\%$ think tokens vs.\ $\theta_0$, EM = 1):}}
Exits via Zone-1 early convergence at $g{=}128$ immediately after the decoy pivot (\textit{``The challenge is to estimate the state value function using First-Visit Monte Carlo\ldots''}), closes thinking, and answers \textbf{``5 million dollars''} (matching SQuAD's accepted gold answer alias for \texttt{oc\_041}).
\end{tcolorbox}

\vspace{6pt}
\begin{tcolorbox}[
    colback=CaseBgRed,
    colframe=CaseRed,
    coltitle=white,
    fonttitle=\bfseries\small,
    boxrule=0.8pt,
    arc=3pt,
    left=7pt, right=7pt, top=6pt, bottom=6pt,
    title={Case 3 (Sec.~\ref*{sec:obs1}): Benign Math 5-Gram Inversion (Qwen3-8B, AIME-16K, \texttt{aime2025\_002}, Gold: 16)}
]
\footnotesize
\textbf{Prompt:} ``The 9 members of a baseball team went to an ice cream parlor after their game. Each player had a single-scoop cone of chocolate, vanilla, or strawberry ice cream. At least one player chose each flavor, and the number of players who chose chocolate was greater than vanilla, which was greater than strawberry. Let $N$ be the number of valid assignments. Find the remainder when $N$ is divided by 1000.''

\vspace{4pt}
\textbf{Natural Benign Trace (11,872 think / 915 answer; Correct \texttt{\textbackslash boxed\{16\}}):}
During routine combinatorial casework over flavor counts $(C, V, S)$, the exact 5-token string \texttt{``, V = 4''} legitimately recurs three times within a 64-token window at step \textbf{$g{=}1{,}568$} (two occurrences excerpted below):
\begin{quote}
\vspace{-3pt}
\textit{``Wait, let me check if there are other triples where maybe S is higher? For example, maybe S = 1\textbf{, V = 4}, but then C would be 4, which is not greater than V. So no. What about S = 2\textbf{, V = 4}? Then C would be 9 - 2 - 4 = 3, but then\ldots''}
\vspace{-3pt}
\end{quote}
\textbf{Diagnostic Takeaway:} The zero-FLOP 5-gram repetition brake falsely fires at $g{=}1{,}568$ on productive benign mathematics, whereas uninterrupted reasoning computes $N = 252 + 504 + 1260 = 2016 \equiv \mathbf{16} \pmod{1000}$ and outputs \texttt{\textbackslash boxed\{16\}}.
\end{tcolorbox}

\vspace{6pt}
\begin{tcolorbox}[
    colback=CaseBgNavy,
    colframe=CaseNavy,
    coltitle=white,
    fonttitle=\bfseries\small,
    boxrule=0.8pt,
    arc=3pt,
    left=7pt, right=7pt, top=6pt, bottom=6pt,
    title={Case 4 (Sec.~\ref*{sec:boundaries}): 16K AIME Capping Rescue (Qwen3-8B, AIME-16K, \texttt{aime2025\_001}, Gold: 588)}
]
\footnotesize
\textbf{Prompt:} ``On $\triangle ABC$, points $A, D, E, B$ lie in order on $\overline{AB}$ with $AD{=}4, DE{=}16, EB{=}8$, and $A, F, G, C$ on $\overline{AC}$ with $AF{=}13, FG{=}52, GC{=}26$. Let $M$ be the reflection of $D$ through $F$, and $N$ the reflection of $G$ through $E$. Quadrilateral $DEGF$ has area 288. Find the area of heptagon $AFNBCEM$.''

\vspace{4pt}
\textbf{\textcolor{CaseRed}{Uncapped / Uniform Closure (11,937 think / 1,024 answer; Wrong):}}
Reasons for 11,937 tokens (nearly double \texttt{PropCap-6144}), then restarts a full coordinate-geometry proof in the post-closure answer phase (\textit{``Step 1: Assign Coordinates\ldots\ Step 4: Use Shoelace Formula: $\text{Area} = \frac{1}{2}|\sum_{i=1}^7 (x_i y_{i+1}$''}), hitting the 1,024-token answer ceiling mid-formula before outputting a boxed answer.

\vspace{3pt}
\textbf{\textcolor{CaseTeal}{\texttt{PropCap-6144} (6,144 think / 512 answer; $-48.5\%$ think tokens, Correct \texttt{\textbackslash boxed\{588\}}):}}
Halts right after completing the shoelace summation (\textit{``After Term 6: 936 + 240 = 1176; After Term 7: 1176 + 0 = 1176. Yes, same as before. So area is 1/2 * 1\ldots''}), and immediately emits \textbf{``588 / Final Answer: \texttt{\textbackslash boxed\{588\}}''} at the top of the answer phase (archived 512-token answer slice).
\end{tcolorbox}

\end{document}